\RequirePackage{amsthm}
\documentclass[pdflatex,sn-basic]{sn-jnl}

\usepackage{graphicx}
\usepackage{multirow}
\usepackage{amsmath,amssymb,amsfonts}

\usepackage{mathrsfs}
\usepackage[title]{appendix}
\usepackage{xcolor}
\usepackage{textcomp}
\usepackage{manyfoot}
\usepackage{booktabs}
\usepackage{array}
\usepackage{algorithm}
\usepackage{algorithmicx}
\usepackage{algpseudocode}
\usepackage{listings}
\usepackage{tikz}
\usetikzlibrary{arrows.meta,positioning,shapes.geometric}

\theoremstyle{thmstyleone}
\newtheorem{theorem}{Theorem}
\newtheorem{proposition}[theorem]{Proposition}
\newtheorem{corollary}[theorem]{Corollary}

\theoremstyle{thmstyletwo}

\theoremstyle{thmstylethree}
\newtheorem{definition}{Definition}

\newcommand{\R}{\mathbb{R}}
\newcommand{\cv}{C}
\newcommand{\acc}{A}
\newcommand{\gini}{G}
\newcommand{\mg}{M}
\newcommand{\key}[1]{\texttt{\detokenize{#1}}}

\begin{document}

\title[Joint feasibility of event-sequence statistics]{Joint feasibility of event-sequence statistics under count and calendar constraints}

\author*[1]{\fnm{Colin} \sur{Priest}}\email{c.priest@unsw.edu.au}

\affil*[1]{\orgdiv{School of Risk and Actuarial Studies}, \orgname{University of New South Wales}, \orgaddress{\city{Sydney}, \state{NSW}, \country{Australia}}}

\abstract{A conditional generator of event timestamps is often asked to reproduce several whole-sequence summaries of the same history, such as the coefficient of variation, serial correlation and acceleration of its gaps, or its weekday entropy. A requested vector can lie within the attainable range of every summary and of every pair of summaries even when no sequence satisfies all of them. We give a five-event example over a 60-day window in which each pair of three gap statistics has a witness sequence but the triple is certifiably impossible, and the same triple is attainable at 10, 20 and 40 events. We study this joint feasibility problem for 28 production summaries of sequences with fixed count, first timestamp and span, specify the feature map exactly, and identify its deterministic aliases. Known bounds on Gini's mean difference give the exact attainable region of clumpiness at a fixed maximum gap; these regions show that increasing the count can admit some requests and exclude others. We describe a checker that returns a verified witness, a replayable exact-rational exclusion certificate or an explicit unknown. In a study of 2,304 requests built from 64 paired source blocks, the checker found witnesses for all 768 coherent controls; of the 1,536 donor-mixed requests, 838 had a witness, 350 were certified incompatible and 348 remained unresolved. Search achieved lower error at forty events than at five in two of three window settings, but bounds on the corresponding differences in minimum achievable error included zero in all three.}


\maketitle

\section{Introduction}\label{sec:intro}

Consider five purchases, with 60 days between the first and the last. Can their four gaps have a coefficient of variation $\cv$ near 1.093, a lag-one serial correlation $R$ near 0.010 and an acceleration ratio $\acc$ near 3.470? Here $\acc$ compares the elapsed times from the first purchase to the second and from the third to the fifth (Section~\ref{sec:domain}). We allow errors of 0.05 in $\cv$ and $R$ and 0.1 in $\log\acc$. Gaps of 3, 5, 9 and 43 days meet the first two requirements. Table~\ref{tab:intro} gives two other histories, one for each of the remaining pairs. No choice of four gaps meets all three requirements together. With 10, 20 or 40 purchases over the same 60 days, all three can be met.

\begin{table}[!ht]
\caption{Five-event witnesses for each pair of the request $(\cv,R,\acc)\approx(1.093,0.010,3.470)$ (target 1113). Each row is a different sequence over a 60-day window, given by its four consecutive gaps in days; values were recomputed with the production calculator. The last column is the larger of the two retained normalised residuals; a value at most one meets the request.}\label{tab:intro}
\footnotesize
\begin{tabular*}{\textwidth}{@{\extracolsep\fill}llll}
\toprule
Retained statistics & Gaps (days) & Retained values & Largest residual \\
\midrule
CV and serial correlation & 3, 5, 9, 43 & $\cv=1.0873$, $R=0.0113$ & 0.124 \\
CV and acceleration & 42, 0, 4, 14 & $\cv=1.0934$, $\acc=3.5000$ & 0.086 \\
Serial correlation and acceleration & 33, 13, 0, 14 & $R=0.0162$, $\acc=3.5357$ & 0.187 \\
\botrule
\end{tabular*}
\end{table}

In customer-base analysis, \citet{Zhang2015} found that knowing whether a customer buys in bursts improves predictions based on recency and frequency. \citet{Platzer2016} found predictive value in the regularity of the gaps between purchases. The distribution of card transactions across hours and weekdays also carries information about financial difficulty \citep{Singh2015} and customer churn \citep{Kaya2018}. These statistics can serve as targets for a synthetic history. If they all come from one record and we keep its count, endpoints and feature definitions, the record itself supplies a solution. Taking gap variability from one customer and the weekday pattern from another removes that guarantee.

We study 28 summaries of event timestamps, holding the count and both endpoints fixed and allowing events to share a timestamp. Some conflicts follow directly from the way the summaries are calculated. For counts from five to forty, for instance, the calculator's clustering score is exactly the coefficient of variation of the gaps. Disjoint target bands for these two statistics rule out a request immediately. The conflict in Table~\ref{tab:intro} takes more work to establish. The four gaps have three free coordinates, and the three statistics vary independently near one interior point (Proposition~\ref{prop:jac}). To rule out the requested triple, we use a covering proof over all non-negative four-gap vectors whose entries sum to 60 days.

Clumpiness admits a simpler calculation. We measure it by the Gini coefficient of the gaps and use bounds on Gini's mean difference from \citet{Kvalseth2015} to obtain its full range when the largest gap occupies a given share of the span. The ranges for five and eight events show how increasing the count can make a previously attainable request impossible. We also give an exact test for clumpiness, largest gap and $\cv$ together on the real-valued gap simplex, implemented for three to five events. For order-sensitive statistics, we derive a sharp upper bound on $R\cv^2$ that complements the known upper limit on $R$ alone \citep{Kan2010}.

For a full request, the checker accepts a match only after recomputing the requested summaries from the proposed timestamps. An exclusion requires a certificate that can be checked in exact rational arithmetic. A request remains unresolved when neither check succeeds within the computational budget. We evaluated the checker on 2,304 requests from 64 paired blocks of synthetic donors. Each block supplied controls drawn from single histories and requests made by mixing groups of statistics across donors. We extended the comparison to nine event counts. In a separate pilot, we examined which requests could be made feasible by dropping one statistic and how closely the search could match the original targets.

\section{Why targeting these statistics is hard}\label{sec:hard}

\paragraph{A motivating benchmark.} \citet{Goh2008} observed that existing models of bursty dynamics fail to reproduce the burstiness and memory measured in real systems. A two-dataset benchmark of four generators run alongside this study also found that generated and observed sequences could be distinguished on timing features (Table~\ref{tab:benchmark}). For each model and dataset, 1,000 generated sequences were compared with 1,000 real reference sequences by a gradient-boosted classifier \citep{Friedman2001} with five-fold out-of-fold predictions on 25 features (the three aliases excluded); \citet{Osin2026} use a history-conditioned version of the same real-versus-generated classifier test to score realism in event-sequence forecasting. The generators were a conditional diffusion model and an autoregressive transformer trained in the project, a genetic-algorithm search, and an implementation of Time Weaver \citep{Narasimhan2024}, which was unconditional in this configuration. Every model was separable from the real data on at least one dataset. The transformer was almost perfectly separable (ROC AUC 0.99 and 0.98), and the genetic search came closest on Online Retail II (0.55). The largest univariate Kolmogorov--Smirnov distances were model-specific but mostly calendar features: the weekend share for diffusion and Time Weaver, and the outside-working-hours share for the transformer, with Kolmogorov--Smirnov distances up to 0.85. AUC and the marginal Kolmogorov--Smirnov distances measure differences between sets of sequences, and an AUC near 0.5 does not by itself establish distributional equivalence. Neither tells us whether an individual request has a solution, so the benchmark serves only as motivation; improving these generators is outside the scope of the paper. BPI generators were trained and scored on an event log reconstructed with the correct trace identifiers; a control retraining on the historical extraction, whose trace defect is described under Data availability, found no detectable difference. Between-seed standard deviations ranged from 0.001 to 0.009 on Online Retail II and from 0.002 to 0.029 on BPI, so a single training run cannot resolve AUC differences of this size. Our own controlled study points the same way for search: under a fixed budget, the mean achieved error on full 28-feature targets was 0.725 higher at five events than at forty in month-boundary windows and 1.633 higher in long windows (Section~\ref{sec:achieved}). Neither a separability score nor an achieved error can say whether a particular missed request was attainable; that needs the per-request classification developed in this paper. The benchmark targets themselves are not such a test: a conditioning summary computed from a real sequence with the same anchors and calculator has that sequence as a witness.

\begin{table}[!tbp]
\caption{Real-versus-generated separability: ROC AUC of a gradient-boosted classifier (five-fold, out of fold) on 25 of the 28 production features (the aliases burstiness, regularity and clustering are omitted), 1,000 sequences per side, given as the mean $\pm$ between-seed standard deviation over five training seeds (five search seeds for the genetic search). Within each dataset the generation seed (20261006), the conditioning sources and the real reference sequences are fixed, so the spread reflects training (or search) alone. BPI generators were trained and scored on the trace-correct extraction (see text). Values near 0.5 mean this classifier did not separate the sets; they are not tolerance hit rates. Diffusion uses guidance scale 1.5; scales 0, 1 and 2 gave five-seed means of 0.83--0.89 (Online Retail II) and 0.57--0.86 (BPI). Features were computed with the frozen calculator used by the controlled studies (SHA-256 \texttt{6ca84aa3\ldots}), which predates the serial-correlation centring correction noted in Appendix~\ref{app:supp}. Classifier folds are grouped by paired real entity for the conditional models and the genetic search, and only stratified for the unconditional Time Weaver. Per-seed values with their 95\% bootstrap intervals, and the original single benchmark runs, are in the replication package.}\label{tab:benchmark}
\footnotesize
\begin{tabular*}{\textwidth}{@{\extracolsep\fill}lll}
\toprule
Generator & Online Retail II & BPI Challenge 2017 \\
\midrule
Genetic search & 0.555 $\pm$ 0.009 & 0.689 $\pm$ 0.010 \\
Diffusion (conditional) & 0.831 $\pm$ 0.007 & 0.658 $\pm$ 0.021 \\
Time Weaver (unconditional configuration) & 0.928 $\pm$ 0.004 & 0.874 $\pm$ 0.002 \\
Transformer (autoregressive) & 0.994 $\pm$ 0.001 & 0.981 $\pm$ 0.004 \\
\botrule
\end{tabular*}
\end{table}

\paragraph{Whole-sequence statistics versus one-event-at-a-time generation.} Autoregressive generators, including neural temporal point processes \citep{Du2016,Mei2017,Zuo2020,Shchur2020}, emit one event at a time, whereas most of the statistics considered here are functions of the whole sequence. With fixed count and span the gaps sum to the span, so the last gap is determined by the earlier ones. Clumpiness, the maximum-gap share, CV, skewness and kurtosis depend on all gaps jointly. The production acceleration splits the sequence at $\lfloor n/2\rfloor$ and so depends on the final count. Calendar entropies, modes with chronological tie-breaking and occupied-label counts depend on the whole histogram, and relative-week seasonality is computed from the Fourier transform of all weekly bins. A sampler that conditions only on the past can reach a global target by chance, but it can guarantee a match only if its transition rules preserve the existence of a feasible completion; at the least it must track the remaining budget of span and count, and deciding whether a completion exists is itself the feasibility problem studied here.

\paragraph{Discrete and non-differentiable statistics.} Modes and occupied-label counts are argmax and counting functions. Calendar proportions take values in the lattice $\{0,1/n,\dots,1\}$ and calendar entropies are functions of integer histograms. The maximum gap, the clipping of acceleration and moments, the 0.1-day acceleration floor and the weekly binning introduce branches. Calendar counts are locally constant between bin boundaries, so their gradients are zero almost everywhere; maximum gaps and clipped ratios are piecewise differentiable. Direct differentiation through the piecewise-constant calendar statistics therefore gives no useful gradient, so gradient-based conditioning on them needs differentiable surrogates, and those surrogates can be inaccurate exactly at the boundaries that matter. Saturating normalisation in a conditioning pipeline is also non-injective: a clipped coordinate represents a range of raw targets, not one value.

\paragraph{Incoherent combinations.} Some requests have no solution at all. They include pairwise-feasible but jointly impossible triplets, count-dependent regions and contradictions induced by rounding. The rest of the paper asks when a combination of target values admits a sequence.

\section{Related work}\label{sec:related}

\paragraph{Uses of the statistics.} The 28 features are standard summaries of event timing. In customer-base analysis, recency--frequency models \citep{Fader2005} are extended by clumpiness \citep{Zhang2015} and timing regularity \citep{Platzer2016}; the relationship length, time to first purchase and day-level changes before churn also predict defection, value and retention \citep{Buckinx2005,Voigt2016,Schweidel2008,Alboukaey2020}, and whether a current silence signals attrition is judged against the customer's past gaps \citep{Schmittlein1987,Platzer2016}, of which the maximum gap is the longest already survived. \citet{Zhang2015} propose a family of clumpiness measures; ours is the specific Gini coefficient of gaps in \eqref{eq:gini}. Likewise our serial correlation \eqref{eq:serial} is a single-mean adjacent-product ratio, not the memory coefficient of \citet{Goh2008}, which correlates the two lagged subvectors with their own means and standard deviations. Burstiness and memory are standard in the physics of human dynamics \citep{Goh2008,Barabasi2005}, where finite-size effects on burstiness are large \citep{Kim2016}; moments, serial correlation and seasonality are standard global time-series characteristics and feature-library components \citep{Wang2006,Fulcher2014,Christ2018,Lubba2019}; and process mining analyses case timing and waiting times in event logs \citep{vanderAalst2016,Sperka2023,Lashkevich2024}. The calendar statistics reflect circadian and weekly cycles \citep{Malmgren2008}. Entropy-based regularity measures are used for mobility, consumer visits, daily routines and mental-health sensing \citep{Song2010,Krumme2013,Eagle2009,Saeb2015,OpokuAsare2021}, and hour-of-day and day-of-week entropies predict financial distress and churn from card transactions \citep{Singh2015,Kaya2018}; \citet{Singh2015} normalise by the number of occupied bins, whereas \citet{Kaya2018} normalise by the total number of bins, as the production features here do. Calendar timing summaries also appear in retail profiling \citep{Guidotti2018,Namin2019}, crime timing \citep{Felson2003}, card-fraud and bot detection \citep{Bahnsen2015,Ferrara2016}, accidents, injuries and hospital outcomes \citep{Folkard2003,Folkard2005,Card1996,Bell2001,Mitler1988,Dinges1995,Wigglesworth2006,Fontaneda2024,Jung2022,Szostak2019,Alahmad2025}, insurance claims \citep{Verrall2016,Li2013}, transaction monitoring for money laundering \citep{Jullum2020,Ketenci2021,Starnini2021}, and the regularity and frequency of primary care \citep{Rose2019,Khazen2023,Hauswaldt2013,Sandvik2018}.

\paragraph{Event-sequence generators and their objectives.} Temporal point process models are classically specified by a conditional intensity \citep{Hawkes1971,Daley2003}. Neural variants parameterise the intensity or the inter-event density with recurrent or attention-based encoders \citep{Du2016,Mei2017,Zuo2020,Shchur2020}, and the negative log-likelihood is the default training objective for neural and classical models alike \citep{Shchur2021}. Language models fine-tuned on event sequences keep a likelihood objective: TPP-LLM adds event-type and event-time losses to the log-likelihood \citep{Liu2024}, and Language-TPP trains by next-token prediction on byte-tokenised times \citep{Kong2025}. Likelihood-free alternatives fit a model to sets of training sequences: by a Wasserstein adversarial objective \citep{Xiao2017}, by diffusion that adds and thins points \citep{Ludke2023,Ludke2024}, or by flow matching \citep{Kerrigan2024}. For regularly sampled time series, CSDI \citep{Tashiro2021} and Time Weaver \citep{Narasimhan2024} are trained by conditional denoising, conditioned on observed values and on categorical and continuous metadata respectively, and TimeGAN combines adversarial, supervised and reconstruction losses in a learned embedding space \citep{Yoon2019}. Table~\ref{tab:generators} records, from each original paper, the training objective, the conditioning input and the evaluation. None of these models conditions on, or is trained against, a whole-sequence timing statistic such as clumpiness, the coefficient of variation or serial correlation of gaps, or a calendar entropy. They are evaluated by held-out likelihood, next-event accuracy and error, distances between sets of sequences such as the maximum mean discrepancy, or scores computed in a learned embedding. The only whole-sequence statistic in these evaluations is the event count, compared as a distribution over sequences \citep{Ludke2023,Ludke2024}. Benchmarks for synthetic sequences go further but remain at the level of population distributions. Seq2Synth compares real and synthetic distributions of pooled inter-arrival times, trajectory durations and sequence lengths \citep{Kwon2026}, and a benchmark for event-sequence forecasting scores realism with a history-conditioned real-versus-generated classifier and with distances between per-feature marginal distributions \citep{Osin2026}. Neither compares per-sequence shape statistics such as those above, and neither asks whether a requested combination of statistics is attainable. When the statistics of this paper are required, they enter as conditioning inputs or auxiliary losses designed by the user, as in the project diffusion model of Section~\ref{sec:hard}. The exception lies outside machine learning. Constructive algorithms from the physics of bursty dynamics generate sequences with a prescribed inter-event time distribution and a prescribed memory coefficient \citep{Masuda2018,Jo2019}. They target these two statistics in large-sample expectation, checked on sequences of $10^5$ gaps, rather than exactly in one short sequence, and the attainable memory coefficient is bounded by the shape of the gap distribution \citep{Guo2017} and by the copula family used \citep{Jo2019}. That is a feasibility question of the kind studied here, for one pair of statistics in the limit of long sequences. Two constructive methods outside event-sequence modelling are close in spirit. Statistical reconstruction of point patterns \citep{Tscheschel2006} searches by simulated annealing for a point pattern whose summary characteristics match prescribed ones, and GRATIS \citep{Kang2020GRATIS} tunes mixture autoregressive models to generate time series whose features approach requested values. Both construct approximate matches; neither certifies that a requested combination is unattainable, which is the capability our exclusion certificates add for finite sequences with ordered gaps and calendar labels. Sample-level evaluation of synthetic data \citep{Alaa2022} likewise assumes that the reference is attainable.

\begin{table}[!tbp]
\footnotesize
\caption{Training objective, conditioning input and evaluation of representative event-sequence and time-series generators, as stated in the original papers. None of the learned models is trained against, or conditions on, a vector of whole-sequence timing statistics; the event count, compared as a distribution, is the only such statistic used in their evaluation. The last row is a constructive algorithm, not a trained model, and does target two such statistics. Quotations supporting every cell are in the replication package.}\label{tab:generators}
\begin{tabular*}{\textwidth}{@{\extracolsep\fill}>{\raggedright\arraybackslash}p{0.19\textwidth}>{\raggedright\arraybackslash}p{0.23\textwidth}>{\raggedright\arraybackslash}p{0.18\textwidth}>{\raggedright\arraybackslash}p{0.25\textwidth}}
\toprule
Model & Training objective & Conditions on & Evaluated by \\
\midrule
RMTPP \citep{Du2016} & Likelihood & Event history & Next-event prediction \\
Neural Hawkes \citep{Mei2017} & Likelihood & Event history & Held-out log-likelihood; next-event prediction \\
Transformer Hawkes \citep{Zuo2020} & Likelihood & Event history & Log-likelihood; type accuracy; time RMSE \\
Intensity-free TPP \citep{Shchur2020} & Likelihood (inter-event density) & Event history & Negative log-likelihood \\
TPP-LLM \citep{Liu2024} & Likelihood plus type and time losses & Event history and text & Log-likelihood; type accuracy; time RMSE \\
Language-TPP \citep{Kong2025} & Next-token likelihood & Event history and text & Time RMSE; type accuracy; ROUGE-L \\
WGAN-TPP \citep{Xiao2017} & Adversarial (Wasserstein) & Noise only & QQ plot of rescaled gaps; intensity error \\
Add and Thin \citep{Ludke2023} & Diffusion (ELBO-equivalent loss) & None, or a history window & MMD; Wasserstein distance of event counts \\
Point Set Diffusion \citep{Ludke2024} & Diffusion (ELBO-connected loss) & None, or observed points & Sequence-length and counting distances \\
EventFlow \citep{Kerrigan2024} & Flow matching; count cross-entropy & Event history & MMD on a sequence distance \\
TimeGAN \citep{Yoon2019} & Adversarial, supervised and reconstruction & Noise only & Discriminative and predictive scores \\
CSDI \citep{Tashiro2021} & Conditional denoising (score matching) & Observed values & CRPS; MAE \\
Time Weaver \citep{Narasimhan2024} & Conditional denoising & Categorical and continuous metadata & J-FTSD; train on synthetic, test on real \\
\midrule
Copula algorithm \citep{Jo2019} & None (constructive sampling) & Gap distribution and memory coefficient & Both statistics measured on $10^5$-gap sequences \\
\botrule
\end{tabular*}
\end{table}

\paragraph{Feasibility of specified inputs.} The closest methodological analogue is the feasibility of a covariance matrix for given marginals in simulation input modelling, where transformations of Gaussian processes are used to match specified marginals and dependence \citep{Cario1996}. \citet{Ghosh2002} give a computational procedure that, for almost every covariance matrix, either constructs a random vector with the required marginals and covariance or proves that none exists, and \citet{Ghosh2003} show that the normal-to-anything transformation fails increasingly often as dimension grows. Our setting differs in that the object is a single finite sequence rather than a distribution, the constraints are branch-defined statistics rather than moments, and calendar structure is essential, but the witness-or-certificate logic is the same. Bounds on cell entries of contingency tables given margins \citep{Dobra2000} and algebraic sampling from conditional distributions on fibres of sufficient statistics \citep{Diaconis1998} address the related question of which integer tables are consistent with given summaries. Approximate Bayesian computation conditions on summary statistics \citep{Beaumont2002} and so faces the same question whenever observed summaries are rounded or combined.

\paragraph{Mathematical tools.} Several of our bounds rest on established inequalities. Samuelson's inequality bounds the deviation of an observation from the sample mean \citep{Samuelson1968}; Pearson's inequality relates kurtosis and skewness \citep{Pearson1916,Wilkins1944}; finite-sample bounds on standardised moments are given by \citet{Dalen1987}. The Gini coefficient and its geometry are treated by \citet{Yitzhaki2013}, majorisation and Schur-convexity by \citet{Marshall2011}, and majorisation bounds on Gini's mean difference by \citet{Kvalseth2015}. The truncated moment problem is surveyed by \citet{Schmudgen2017}. Our exclusion certificates use interval arithmetic and branch and bound \citep{Moore2009}, exact rational linear algebra and Farkas-type duals. The table at the end of Section~\ref{sec:exact} labels each of its results as new, an extension of known results, or an application of known results.

\section{Domain, metric semantics and evidence}\label{sec:domain}

\subsection{Admissible domain}

\begin{definition}[Endpoint-conditioned domain]\label{def:domain}
Fix an event count $n\ge 2$, a first timestamp $s$ and a span $T>0$ (in days). An \emph{admissible sequence} is $t=(t_1,\dots,t_n)$ with $s=t_1\le t_2\le\dots\le t_n=s+T$. Coincident events are allowed. Write $m=n-1$ for the number of gaps $d_i=t_{i+1}-t_i\ge 0$, and $x_i=d_i/T$ for the normalised gaps, so that $x\in\Delta_m=\{x\in\R^m_{\ge0}:\sum_i x_i=1\}$.
\end{definition}

The domain has $n-2$ free continuous coordinates. It differs from a free observation window in which the first and last events may move; results for one domain do not transfer automatically to the other. Some exploratory work in the project also used finite timestamp grids, but all results reported in the main text are for the continuous domain unless stated otherwise. Calendar features depend on $s$ itself, not only on $T$, so $s$ is an explicit input of every calendar check (Section~\ref{sec:checker}).

\subsection{The feature map}

Let $F$ map an admissible sequence to its 28 production features. Table~\ref{tab:features} lists them; Appendix~\ref{app:spec} gives every branch and guard. Throughout, $\mu=T/m$ is the mean gap, $\sigma$ the population standard deviation of gaps ($\mathrm{ddof}=0$), $\cv=\sigma/\mu$, $Q=\sum_i x_i^2$, $\mg=\max_i x_i$ and
\begin{equation}\label{eq:gini}
\gini=\frac{1}{m}\sum_{i<j}|x_i-x_j|=\frac{1}{m}\sum_{i=1}^m (2i-m-1)\,x_{(i)},
\end{equation}
the uncorrected Gini coefficient of the gaps, where $x_{(1)}\le\dots\le x_{(m)}$.

\begin{table}[!tbp]
\caption{The 28 production features. Times are in days. Full branch definitions are in Appendix~\ref{app:spec}.}\label{tab:features}
\footnotesize
\begin{tabular*}{\textwidth}{@{\extracolsep\fill}lp{0.62\textwidth}}
\toprule
Feature & Definition (positive-span branch) \\
\midrule
\key{evt_count} & $n$ \\
\key{evt_span} & $T=t_n-t_1$ \\
\key{evt_rate} & $n/T$ \\
\key{evt_time_to_first_event} & $\max(0,t_1-o)$ for a fixed calculator origin $o$ \\
\key{evt_acceleration} & $\acc$ in \eqref{eq:acc} for $n\ge4$; $1$ otherwise \\
\key{evt_burstiness} & $(\sigma-\mu)/(\sigma+\mu)$ \\
\key{evt_dormancy} & $\mg$ \\
\key{evt_regularity} & $1/(\sigma/\max(\mu,10^{-12})+10^{-6})$ if $\sigma>0$; $10^6$ if $\sigma=0<\mu$ \\
\key{ts_hour_entropy} & Shannon entropy of hour-of-day counts divided by $\log 24$ \\
\key{ts_hour_mode} & Modal hour; ties to the label first encountered chronologically \\
\key{ts_hour_n_unique} & Number of occupied hour labels \\
\key{ts_hour_prop_outside_work} & Share of events with hour $<9$ or $\ge17$ \\
\key{ts_dow_entropy} & Weekday entropy divided by $\log 7$ \\
\key{ts_dow_mode} & Modal weekday (Monday $=0$), chronological tie rule \\
\key{ts_dow_n_unique} & Number of occupied weekday labels \\
\key{ts_dow_prop_weekend} & Share of events on Saturday or Sunday \\
\key{ts_month_entropy} & Month-label entropy divided by $\log 12$ \\
\key{ts_month_mode} & Modal month label (January $=1$), chronological tie rule \\
\key{ts_month_n_unique} & Number of occupied month labels (not year--month pairs) \\
\key{ts_iet_mean} & $\mu$ \\
\key{ts_iet_std} & $\sigma$ \\
\key{ts_iet_cv} & $\cv=\sigma/\mu$ \\
\key{ts_iet_skewness} & Biased standardised third moment if $m\ge3$ and $\sigma>10^{-10}$; else $0$; clipped to $[-100,100]$ \\
\key{ts_iet_kurtosis} & Biased standardised fourth moment minus 3 if $m\ge4$ and $\sigma>10^{-10}$; else $0$; clipped \\
\key{ts_iet_clumpiness} & $\gini$ in \eqref{eq:gini} \\
\key{ts_iet_serial_corr} & $R$ in \eqref{eq:serial} for $m\ge3$; $0$ at zero variance \\
\key{ts_trend_seasonality_strength} & Dominant-to-total Fourier magnitude ratio of centred relative-week counts for $n\ge3$ (Appendix~\ref{app:spec}) \\
\key{ts_trend_clustering} & $\min(\cv,10)$ for $n\ge5$ \\
\botrule
\end{tabular*}
\end{table}

Two features need particular care. With $h=\lfloor n/2\rfloor$, the production acceleration is
\begin{equation}\label{eq:acc}
\acc=\operatorname{clip}\!\left(\frac{n-h}{h}\cdot\frac{\max(t_h-t_1,\,0.1)}{\max(t_n-t_{h+1},\,0.1)},\;0.1,\;10\right),
\end{equation}
so the middle gap $d_h$ is excluded from both half-spans. This is not a ratio of mean gaps. Uniform five-event sequences have $\acc=0.75$ when neither floor is active. If $n\ge4$ and $T\le0.1$ days, both floors bind for \emph{every} admissible sequence, so $\acc=(n-h)/h$ identically: 1 at even counts and $1+1/h$ at odd counts, for example $3/2$, $4/3$ and $8/7$ at 5, 7 and 15 events. The serial correlation is
\begin{equation}\label{eq:serial}
R=\frac{\sum_{i=1}^{m-1} c_ic_{i+1}}{\sum_{i=1}^m c_i^2},\qquad c_i=(d_i-d_1)-\frac{1}{m}\sum_j (d_j-d_1),
\end{equation}
clipped to $[-1,1]$. It is a single-mean adjacent-product ratio, not the Pearson correlation of the two lagged subvectors. Centring the differences $d_i-d_1$ rather than the raw gaps is a numerical-stability correction: direct centring of equal floating-point gaps can manufacture a tiny variance and a spurious correlation of $(m-1)/m$. The corrected calculator returns zero for equal gaps, and the calculator version must therefore be stated when results are reproduced.

\begin{proposition}[Deterministic aliases]\label{prop:alias}
On the positive-span branch with $n$ and $T$ fixed:
(i) $\cv^2=mQ-1$, so $0\le\cv\le\sqrt{m-1}$;
(ii) $\sigma=(T/m)\cv$;
(iii) burstiness equals $(\cv-1)/(\cv+1)$;
(iv) if $\mu\ge10^{-12}$ days, regularity equals $1/(\cv+10^{-6})$ (including $10^6$ at $\cv=0$); below this mean-gap floor it equals $1/(\cv\mu/10^{-12}+10^{-6})$ for $\cv>0$ and $10^6$ at $\cv=0$;
(v) for $5\le n\le 40$, clustering equals $\cv$, because $\cv\le\sqrt{n-2}<10$;
(vi) dormancy equals $\mg$, with $1/m\le\mg\le1$, and $0\le\gini\le(m-1)/m$. At $n=2$ the gap is unique, so $(\mg,\gini)=(1,0)$.
\end{proposition}

\begin{proof}
(i) follows from $\sigma^2=\frac1m\sum d_i^2-\mu^2$ and $d_i=Tx_i$. Items (ii)--(v) are direct substitutions. For (vi), uniform gaps attain $\mg=1/m$ and $\gini=0$; one gap equal to $T$ and all others zero attains $\mg=1$ and $\gini=(m-1)/m$, using coincident events.
\end{proof}

Proposition~\ref{prop:alias} has a practical consequence. Requests for standard deviation, CV, clustering, burstiness and regularity are five encodings of one variance requirement, each with its own tolerance and transformation. They are consistent only if the intersection of the implied CV intervals is non-empty, and independent rounding can empty that intersection (Section~\ref{sec:rounding}). All experimental windows have $\mu$ far above $10^{-12}$ days, so the second branch of (iv) is never active in them; the alias rule of the checker nevertheless uses the piecewise form.

\subsection{Tolerances and error}

A request specifies target values, the active features, a comparison transformation and a tolerance for each. Table~\ref{tab:tol} lists the ordinary tolerances. For a sequence $t$ and request $y$, the error is the maximum normalised residual over active non-anchor features,
\begin{equation}\label{eq:error}
E(t;y)=\max_{k\in\mathcal{K}} \frac{|\phi_k(F_k(t))-\phi_k(y_k)|}{\tau_k},
\end{equation}
where $\phi_k$ is the identity except $\phi=\log$ for acceleration and $\phi=\log1p$ for regularity, and each $\tau_k$ is the ordinary tolerance of Table~\ref{tab:tol} multiplied by a common tolerance multiplier (one throughout this paper). For a mode or an occupied-label count $k$, the term in \eqref{eq:error} is replaced by a fixed residual: zero on exact agreement and two on any mismatch, independent of the multiplier. If no non-anchor feature is active, $E=0$. A request is \emph{valid} when every $\tau_k$ is positive and finite, an active acceleration target satisfies $y_{\rm acc}>0$ and an active regularity target satisfies $y_{\rm reg}>-1$, so that every $\phi_k(y_k)$ is defined; the definitions and results below apply only to valid requests. Production feature values always satisfy these conditions, because acceleration is clipped to $[0.1,10]$ and regularity is positive (Table~\ref{tab:features}), so every request whose targets are production values of real or donor sequences is valid. The hand-specified requests (targets 1113 and 923, the calendar triplet and the examples of Section~\ref{sec:structure}) and the rounded requests of Section~\ref{sec:rounding} also satisfy these conditions, so every request tested in this paper is valid. Count, span, rate, mean gap and time to first event are anchors: they define the domain and are held consistent rather than remixed.

\paragraph{What an acceptance or an exclusion covers.} Four objects must be kept apart. The \emph{real domain} is Definition~\ref{def:domain} with real timestamps; the \emph{representable domain} is its subset with nanosecond timestamps, which is what the production calculator and stored witnesses use. Write $E$ for the error \eqref{eq:error} of a real-valued sequence and $E_{\rm prod}$ for the value the production scorer computes in floating point for a stored nanosecond sequence. The checker answers one question throughout: is there a representable sequence with $E_{\rm prod}\le\theta$, where $\theta=1+10^{-9}$ is the implemented acceptance threshold? The extra $10^{-9}$ absorbs floating-point rounding of a score that is exactly one. This question differs from the ideal real-domain question in two ways, not only at the cutoff: the domain is the finite nanosecond grid rather than the real line, which can change feasibility far from any threshold, and $E_{\rm prod}$ is a binary64 evaluation, whose rounding has no guaranteed direction. The paragraph on production and real errors below relates the two for the main study, and Section~\ref{sec:empirical} reports the cutoff sensitivity. A \emph{witness} is a stored representable sequence with $E_{\rm prod}\le\theta$ when its features are recomputed by the production calculator. A \emph{certificate} is a statement about the real domain: a replayed exclusion of the closed error ball $\{t:E(t;y)\le\rho\}$ for the radius $\rho$ passed to the certifier. In the original runs the classification rules used $\rho=1$ with every target interval widened outward by its rule guard (the \emph{historical rule}); the threshold audit in Section~\ref{sec:empirical} shows that every main-study exclusion also holds at $\rho\ge1+10^{-6}$. Excluding the closed real ball at the cutoff rules out a real solution. A larger radius supplies a margin for transfer to the production scorer, used in the paragraph on production and real errors below. Scaling every half-width $\tau_k$ by $\rho$ covers the scorer allowance in the units of each feature, whether raw, log-transformed or normalised; it is not left to a fixed guard, which for a raw feature with a large tolerance could be smaller than $\tau_k10^{-9}$. Each rule then widens the scaled target intervals outward by its own guard: $10^{-9}$ in feature units (as an exact fraction) in every rule used by the main study, larger guards of $10^{-8}$ to about $10^{-7}$ in later rules, and two microseconds on timestamps in the acceleration and calendar-gap rules. For acceleration the scaled interval is $[\max(0.1,ae^{-\rho w})-10^{-9},\min(10,ae^{\rho w})+10^{-9}]$ and regularity is mapped back from $\log1p$ before widening. These guards cover the floating-point computation of the endpoints, which are then converted exactly to rationals, and nanosecond rounding of timestamps. In the main study every transformed target coordinate lies within $10^3\tau_k$ of zero, so float64 rounding of an endpoint is below $10^{-12}\tau_k$; a recomputation on another platform can therefore differ in about the sixteenth significant digit of an endpoint, far inside the guard. This bound concerns the target endpoints only; the difference between a production feature value and its real value, including near a branch or a small denominator, is a separate question treated in the paragraph on production and real errors. Calendar labels use half-open bins; the calendar rules relax each event position to a closed, guard-widened cell interval, so a timestamp on or next to a bin boundary is covered on both sides. Serial correlation is evaluated on the branch $\sum c_i^2>0$, with the zero-variance value treated as a separate branch, and the moment rules carry the $\sigma\le10^{-10}$ suppression branch explicitly. The supplementary guard table lists each rule's guard and boundary treatment with file and line references. Every exclusion in the main study comes from one of five exact-rational rule classes (two-cell calendar enumeration, month-mode acceleration, month-mode gap--acceleration, acceleration--variance relaxation and simplex branch and bound), all with the $10^{-9}$ feature guard and the two-microsecond timestamp guard; a floating-point MILP infeasibility is never counted as an exclusion. Every theorem in Section~\ref{sec:exact} is a statement about the real domain; the decision procedures built on them apply the outward widening before rejecting and an inward contraction before constructing.

\begin{table}[!tbp]
\caption{Ordinary tolerances $\tau_k$.}\label{tab:tol}
\begin{tabular*}{\textwidth}{@{\extracolsep\fill}lr@{\hspace{2em}}lr}
\toprule
Feature & $\tau$ & Feature & $\tau$\\
\midrule
CV, clustering & 0.05 & Burstiness & 0.03\\
Standard deviation & $0.05\mu$ & Each calendar entropy & 0.03\\
Clumpiness, dormancy & 0.02 & Each calendar proportion & 0.05\\
Skewness & 0.1 & Seasonality & 0.03\\
Excess kurtosis & 0.15 & $\log$ acceleration & 0.1\\
Serial correlation & 0.05 & $\log1p$ regularity & 0.1\\
\multicolumn{4}{l}{Modes and occupied-label counts: exact agreement}\\
\botrule
\end{tabular*}
\end{table}

For a request $y$ we distinguish two optimal errors. The \emph{real infimum} $E^*_{\mathbb R}(y)=\inf_t E(t;y)$ is taken over the real domain with the real-valued feature definitions of Appendix~\ref{app:spec}; calendar features are discontinuous in $t$, so it need not be attained. The \emph{production optimum} $E^*_{\rm prod}(y)=\min_t E_{\rm prod}(t;y)$ is taken over the finite set of nanosecond sequences in the window, so it is attained. The two can differ far from any threshold: for three events spanning one nanosecond and a requested maximum-gap share of $0.5$ (tolerance $0.02$), a middle event half a nanosecond from each endpoint gives $E=0$, whereas on the grid the middle event coincides with an endpoint and $E_{\rm prod}=25$. Rounding can also go either way: for three events from Saturday to Monday and a weekend-share target of zero, taking 0.05 as the exact decimal tolerance $1/20$, the exact minimum is $20/3$, while binary64 arithmetic returns $6.666666666666666<20/3$. A stored candidate's score $U=E_{\rm prod}$ is therefore an upper bound on $E^*_{\rm prod}$, and a replayed exclusion of the closed real error ball of radius $r$ gives $E^*_{\mathbb R}\ge r$; neither bound transfers to the other quantity without a further argument, which the paragraph on production and real errors supplies for the main study. A bare scalar bound $E^*_{\mathbb R}\ge1$ would not decide feasibility, because a sequence could attain exactly one. Because categorical mismatches cost exactly two, a closed ball of radius $\rho<2$ requires categorical agreement, whereas from $\rho=2$ upwards a mismatched label is admissible; the error-bound stage therefore enforces modes and occupied-label counts exactly for $\rho<2$ and drops them for $\rho\ge2$, and an error of two need not represent twice a continuous distance.

\paragraph{Production and real errors.} Table~\ref{tab:notation} collects the error quantities and the relations between them. All controlled studies (main, nine-count and pilot), the threshold audit and every final verdict use the frozen production calculator with SHA-256 \texttt{6ca84aa3\ldots}. It evaluates in binary64 the real functions of Appendix~\ref{app:spec}, but it predates the centring correction of \eqref{eq:serial}, which changes only rounding: for equal gaps it can return the spurious value $(m-1)/m$ (for example $2/3$ for three equal 0.1-day gaps, whose real value is zero). A real exclusion therefore does not decide the production question by itself. With four events 0.1 days apart and only serial correlation requested, at target $2/3$ and tolerance $0.05$, the frozen calculator returns $0.6666666666666666$, so the sequence is a production witness; yet every real four-event sequence has $R\le0$ (Proposition~\ref{prop:serial}), so the real ball of radius 13 is excluded. For the main study we established both directions. \emph{Saved candidates.} We enclosed the real error of all 2,304 saved best candidates rigorously: every rational quantity (gaps, moments, the serial ratio, Gini, shares, weekly counts and all branch tests) was computed exactly from the integer-nanosecond timestamps, and the remaining square roots, logarithms and trigonometric values in outward-rounded 60-digit interval arithmetic, taking targets and tolerances as the exact values of their stored binary64 numbers (\texttt{verification/real\_score\_interval\_enclosure.py}). Every enclosure has width below $10^{-57}$, and every enclosure lies within $1.42\times10^{-10}$ of the production score, so $U_{\mathbb R}=U+1.5\times10^{-10}$ is a certified upper bound on $E^*_{\mathbb R}$. Every witness has real error at most $1+9\times10^{-16}<\theta$. \emph{Transfer.} Suppose a nanosecond sequence $t$ passes the production scorer, $E_{\rm prod}(t;y)\le\theta$, for one of the 350 excluded requests. Every request is a full vector, so the production values of the CV and its four aliases lie in their $\theta$-bands, which forces a production CV of at least $0.187$; the production and real CV differ by less than $10^{-13}$ without any floor, so the real CV is at least $0.187$. Count and span are fixed by the request, so the real gap standard deviation is at least that request's own CV floor times its mean gap $T/(n-1)$; the smallest of these 350 products is $9.6\times10^{-5}$ days (combining the global bounds, a span of at least 17 minutes and $n\le40$, gives the weaker $5.6\times10^{-5}$ days). The rounding bounds below use only the CV floor, the span and $n$; the standard-deviation floor serves only to keep the moment-suppression branch $\sigma\le10^{-10}$ out of reach, which either value does. A first-order rounding analysis \citep[chapters 3--4]{Higham2002} then bounds the difference between each production feature read by the five certificate rules of the main study (calendar labels, shares, entropies and modes, acceleration, the CV aliases, serial correlation, Gini, maximum gap and the third and fourth moments) and its real value by $2\times10^{-7}$ tolerance units, with neglected second-order terms smaller by a factor below $10^{-13}$. The largest term comes from the microsecond truncation of the span in clustering and dormancy; neither the zero-variance branch nor the $\sigma\le10^{-10}$ moment suppression can switch, clipping cannot enlarge an absolute error, and calendar labels are computed from integers. Seasonality strength, whose production weekly bins use floating-point division, is read by none of these rules. Hence a production-passing sequence would satisfy every band used by the replayed certificate at radius $1+10^{-6}$, since each such residual is at most $\theta+2\times10^{-7}$; the certificate excludes every such sequence, a contradiction (\texttt{verification/production\_transfer\_check.py}, \texttt{PRODUCTION\_ERROR\_BOUND.md}). Every one of the 350 main-study exclusions is therefore a production exclusion as well as a real one. The argument is made at the cutoff only; we do not claim $E^*_{\rm prod}\ge r-2\times10^{-7}$ at larger reported radii. \emph{Other studies.} All studies were run with the historical rule; the interval enclosure, the threshold audit and the transfer argument were developed afterwards, during revision, and applied to the main study, whose prevalence statement needs them. For the pilot and the five additional counts of the nine-count study we did not repeat the enclosure, the audit or the transfer, and they retain their historical classifications; the matched-constraint study is put on a single real criterion in Section~\ref{sec:ordering}. In the pilot and the five additional counts, an exclusion is a replayed real exclusion under the historical guarded radius-one rule and production incompatibility is not claimed; a reported $r$ is a real exclusion radius, $U$ is a production score, and $U-r$ is a descriptive difference rather than an interval for either optimum.

\begin{table}[!tbp]
\caption{Error quantities and the relations used in the paper. Inequalities marked ``main study'' rest on the audit and the transfer argument of this section.}\label{tab:notation}
\footnotesize
\begin{tabular*}{\textwidth}{@{\extracolsep\fill}lp{0.52\textwidth}l}
\toprule
Symbol & Meaning & Relation \\
\midrule
$E(t;y)$ & Real error \eqref{eq:error} of a real-valued sequence & \\
$E_{\rm prod}(t;y)$ & Binary64 score of a nanosecond sequence by the frozen calculator & \\
$\theta$ & Acceptance cutoff, $1+10^{-9}$ & witness: $E_{\rm prod}\le\theta$ \\
$\rho$ & Radius passed to the certifier (equal to the nominal ladder radius in the original runs) & \\
$E^*_{\mathbb R}$ & Real infimum, $\inf_tE(t;y)$ & $r\le E^*_{\mathbb R}\le U_{\mathbb R}$ (main study) \\
$E^*_{\rm prod}$ & Production optimum over the nanosecond grid & $E^*_{\rm prod}\le U$; $E^*_{\rm prod}>\theta$ for the 350 main-study exclusions \\
$r$ & Largest tested radius whose closed real ball is excluded by a replayed certificate; $r=0$ if no exclusion succeeded & $r\le E^*_{\mathbb R}$ \\
$U$ & Best production score among scored candidates & $U\ge E^*_{\rm prod}$ \\
$U_{\mathbb R}$ & $U+1.5\times10^{-10}$, certified upper bound on the real error of the saved candidate & main study \\
\botrule
\end{tabular*}
\end{table}

\subsection{Evidence classes}

\begin{definition}[Witness, certificate, unknown]\label{def:evidence}
A request is \emph{feasible} if there is a \emph{witness}: an admissible sequence, stored as nanosecond timestamps, whose features recomputed by the production calculator satisfy $E_{\rm prod}\le\theta=1+10^{-9}$. A \emph{certificate} is a \emph{real exclusion} at radius $\rho$: an exclusion of the closed real error ball of radius $\rho$, with every interval widened outward by its guard, over the whole declared real domain, whose arithmetic, assumptions, retained-metric dependencies and branch coverage can be replayed in exact rational arithmetic. The excluded region may be defined by a subset of the features, those the certificate reads. The request is \emph{certified incompatible} if, in addition, a \emph{transfer argument} shows that every nanosecond sequence with $E_{\rm prod}\le\theta$ would lie inside the excluded region. Where no transfer argument is available, the real exclusion is reported as evidence about the real problem and production incompatibility is left open. Otherwise the request is \emph{unknown}.
\end{definition}

A low surrogate loss, a feasible histogram or a surviving interval box is not a witness, and a failed optimisation, a stalled genetic search or a numerical solver's infeasibility status is not a certificate. Numerical calendar MILP exclusions, where they were used, are kept as a separate class and counted as unknown in rational-only headline figures.

\begin{definition}[Inclusion-minimal conflict]\label{def:minimal}
A set $S$ of active features is an \emph{inclusion-minimal real conflict} if a replayed certificate excludes the closed real error ball of radius one for $S$ and, for each $k\in S$, the panel $S\setminus\{k\}$ has a sequence whose real error is at most one. For a triplet, real witnesses for the three pairs suffice. A production witness whose exact residuals are also at most one is a real witness.
\end{definition}

Inclusion-minimal does not mean minimum cardinality among all conflicts in a 28-feature request. Removing a feature must remove it from every proof path: a certificate that uses CV through a variance contraction cannot be reused when CV is deleted, unless a retained alias independently implies the contraction. A full witness is a witness for every deletion, and an exclusion of a relaxed deletion problem excludes the full problem; the checker uses both implications to share evidence safely.

For a design with $N$ targets of which $I$ are certified incompatible and $U$ unknown, the incompatible share in the realised design lies in the interval $[I/N,(I+U)/N]$ of worst-case bounds from unresolved cases; we call these finite-design bounds. They are distinct from sampling uncertainty under the target-construction model, and we report both.

\section{Exact selected-panel results}\label{sec:exact}

This section collects results that decide selected panels exactly. The central result is Theorem~\ref{thm:ginimax}, which gives the attainable region of clumpiness and maximum gap at every count; its envelopes are known bounds, and its use here is Corollary~\ref{cor:nonnest}. Table~\ref{tab:novelty} labels the novelty status of each result after our literature audit.

\subsection{Clumpiness and maximum gap}

\begin{theorem}[Exact clumpiness--maximum-gap region]\label{thm:ginimax}
Let $m\ge2$ ($n\ge3$), $\mg\in[1/m,1]$ and $k=\lfloor 1/\mg\rfloor$. The set of values of $\gini$ attained by $x\in\Delta_m$ with $\max_i x_i=\mg$ is the closed interval
\begin{equation}\label{eq:ginimax}
\mg-\frac1m\;\le\;\gini\;\le\;\frac{m-2k-1+k(k+1)\mg}{m}.
\end{equation}
\end{theorem}

\begin{proof}
\emph{Lower bound.} Fix a sorted $x$ with $x_{(m)}=\mg$. By \eqref{eq:gini}, $m\gini=\sum_{i<j}|x_i-x_j|$. The $m-1$ terms involving the maximum contribute $\sum_{i<m}(\mg-x_{(i)})=m\mg-1$, independent of the other gaps. The remaining terms are non-negative, so $\gini\ge\mg-1/m$, with equality when the other $m-1$ gaps all equal $(1-\mg)/(m-1)\le\mg$.

\emph{Upper bound.} If $\mg=1/m$ the only admissible vector is uniform, $\gini=0$, and the formula gives zero, so assume $\mg>1/m$, whence $k\le m-1$. $\gini$ is convex on $\Delta_m$, being a sum of absolute values of linear forms. Relax the constraint to $x\in P_\mg=\{x\in\Delta_m:x_i\le\mg\}$. The extreme points of the capped simplex $P_\mg$ are the permutations of the vector with $k$ entries equal to $\mg$, one entry $1-k\mg\in[0,\mg)$ and $m-k-1\ge0$ zeros. All have the same Gini coefficient, so the maximum of the convex function $\gini$ over $P_\mg$ equals this common value. Substituting the sorted vector into \eqref{eq:gini} gives
\[
m\gini=\sum_{i=m-k+1}^{m}(2i-m-1)\mg+(2(m-k)-m-1)(1-k\mg)=m-2k-1+k(k+1)\mg.
\]
The extreme points have maximum exactly $\mg$, so the relaxation's maximum is attained in the original set.

\emph{Every intermediate value.} The lower and upper witnesses are both sorted with last coordinate $\mg$. Their convex combinations remain sorted, sum to one and have maximum $\mg$; on sorted vectors $\gini$ is linear by \eqref{eq:gini}, so it interpolates linearly between the endpoints.
\end{proof}

Both envelopes are known as bounds on Gini's mean difference: in the notation of \citet{Kvalseth2015}, the upper envelope is his bound $U_4$ with lower limit $0$ and upper limit $\mg$, obtained from Kemperman's bounded-majorisation maximum \citep[Proposition~5.C.1, p.~192]{Marshall2011}, and the lower envelope is his bound $L_2$; \citet{Kvalseth2018} uses the same device for the Herfindahl--Hirschman index. Kv{\aa}lseth's bounds are attained by the same extremal vectors, so Theorem~\ref{thm:ginimax} only restates them for normalised gap vectors and adds the one-line interpolation above, which gives the whole region that the decision procedure below needs. The upper envelope is continuous at $\mg=1/k$ and piecewise linear with slope $k(k+1)/m$ on each segment. Theorem~\ref{thm:ginimax} yields an exact decision procedure for tolerance rectangles $\gini\in[g_\ell,g_h]$, $\mg\in[\mg_\ell,\mg_h]$: intersect the $\mg$ interval with $[1/m,1]$ and with $\mg\le g_h+1/m$; reject if empty; otherwise the rectangle is feasible exactly when the upper envelope at the largest remaining $\mg$ is at least $g_\ell$. The interpolation constructs a witness with $\gini=\max(g_\ell,\mg-1/m)$. The implementation uses exact rational arithmetic, widens target intervals outward by a timestamp-interface guard before rejecting, contracts them inward before constructing, and recomputes every constructed witness with the production calculator. If the contracted rectangle is empty, or the constructed sequence fails recomputation after nanosecond rounding, the procedure returns no witness and the panel is passed on to the other rules and to search, which may still find a representable solution on the boundary; the panel remains unknown only if no later stage settles it.

\begin{corollary}[Count-indexed regions are not nested]\label{cor:nonnest}
At $\mg=1/2$ the attainable interval is $[1/2-1/m,\;1-2/m]$. It is $[1/4,1/2]$ for $n=5$ and $[5/14,5/7]$ for $n=8$. Hence $(\mg,\gini)=(0.5,0.3)$ is attainable at five events and not at eight, while $(0.5,0.6)$ is attainable at eight events and not at five. Both conclusions persist under the ordinary tolerances of $0.02$ on $\gini$ and $\mg$.
\end{corollary}

\begin{proof}
Substitute $k=2$ into \eqref{eq:ginimax}. For the tolerance statement, at $\gini=0.3\pm0.02$ the $n=8$ rectangle requires $\gini\ge\mg-1/7$, i.e.\ $\mg\le0.32+1/7<0.48$, outside $[0.48,0.52]$. At $\gini=0.6\pm0.02$ and $n=5$, the upper envelope on $\mg\in[0.48,0.52]$ is $(6\mg-1)/4\le1/2$ for $\mg\le1/2$ and $(1+2\mg)/4\le0.51$ for $\mg>1/2$, both below $0.58$.
\end{proof}

\begin{figure}[!tbp]
\centering
\includegraphics[width=0.72\textwidth]{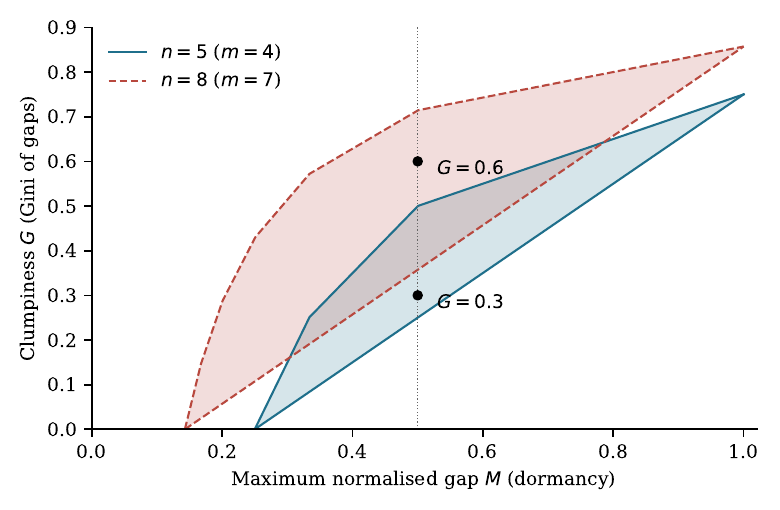}
\caption{Exact attainable regions of clumpiness $\gini$ given the maximum normalised gap $\mg$ (Theorem~\ref{thm:ginimax}) for five events (solid) and eight events (dashed). At $\mg=1/2$ the point $\gini=0.3$ is attainable at five events but not at eight, and $\gini=0.6$ at eight but not at five.}\label{fig:ginimax}
\end{figure}

Figure~\ref{fig:ginimax} draws the two regions. Corollary~\ref{cor:nonnest} needs no optimiser, no learned model and no claim that low-count regions are smaller in general; it shows directly that adding events can remove as well as create attainable combinations.

\subsection{Coefficient of variation and Gini}

\begin{proposition}[Gini--CV sandwich]\label{prop:sandwich}
For $x\in\Delta_m$,
\begin{equation}\label{eq:sandwich}
\frac{(m-1)\cv^2}{m^2}\;\le\;\gini^2\;\le\;\frac{(m^2-1)\cv^2}{3m^2}.
\end{equation}
\end{proposition}

\begin{proof}
Let $z_i=x_{(i)}-1/m$, so $\|z\|^2=Q-1/m=\cv^2/m$, and let $a_i=2i-m-1$, so $\sum_ia_i=0$ and $\|a\|^2=m(m^2-1)/3$. By \eqref{eq:gini}, $m\gini=a^\top z\le\|a\|\|z\|$, which gives the upper bound. For the lower bound, write the sorted centred vector as $z=z_{(1)}\mathbf 1+\sum_{k=1}^{m-1}s_k e_{>k}$ with steps $s_k=z_{(k+1)}-z_{(k)}\ge0$ and $e_{>k}$ the indicator of coordinates above $k$. Projecting onto the zero-sum subspace, $z=\sum_k s_kr_k$ with $\|r_k\|^2=k(m-k)/m$. Then $m\gini=\sum_{i<j}|z_i-z_j|=\sum_k k(m-k)s_k=m\sum_k s_k\|r_k\|^2$. Since $\|r_k\|\ge\sqrt{(m-1)/m}$ for $1\le k\le m-1$, $m\gini\ge\sqrt{m(m-1)}\sum_ks_k\|r_k\|\ge\sqrt{m(m-1)}\|z\|$ by the triangle inequality. Squaring gives the lower bound.
\end{proof}

Both bounds are sharp: the upper bound is attained by equally spaced sorted gaps and the lower bound by $m-1$ equal gaps and one different gap (equality in the triangle step requires a single nonzero step at $k=1$ or $k=m-1$). In the notation of \citet{Barker1983}, who bounds Gini's mean difference by the standard deviation with divisor $n$, the upper bound in \eqref{eq:sandwich} is his upper bound. His lower bound, by contrast, fails for $n\ge4$: four values $0,0,0,1$ give a ratio of $2/\sqrt3\approx1.155$, below his stated minimum of $4/3$, and $n$ values of which one differs give a ratio that tends to zero while his bound tends to one. \citet{Ahmed2018}, using the same pairwise mean difference and divisor-$n$ standard deviation, had already found simulated samples of sizes 4 to 25 whose ratio fell below Barker's lower bound; what the sharp lower bound in \eqref{eq:sandwich} adds is a proof of the correct minimum and of when it is attained. In Barker's normalisation that minimum ratio is $2/\sqrt{n-1}$, which agrees with his value only for $n\le3$ (\texttt{verification/barker1983\_check.py}).

The panel (CV, Gini, maximum gap) can be decided exactly by the following argument, which works in any finite dimension; the reported implementation covers three to five events. On sorted gaps, $\gini$ and $\mg$ are linear, so their tolerance intervals cut out a compact convex polytope $P\subset\Delta_m$. After intersecting the CV band with $[0,\infty)$, it is an interval $I$ for $Q=(1+\cv^2)/m$. Because $P$ is connected and $Q$ is continuous, the image $Q(P)$ is the interval $[\min_PQ,\max_PQ]$, and the panel is feasible exactly when $P\neq\emptyset$ and $I\cap Q(P)\neq\emptyset$. The minimum of the convex function $Q$ is found by rational projection onto the faces of $P$ and the maximum by enumerating its rational vertices; interpolating the extremisers constructs a witness, which requires solving a scalar quadratic and can produce an irrational timestamp that is then rounded and re-verified. At three events the panel is completely explicit: the sorted gaps are $((1-\cv)/2,(1+\cv)/2)$ with $0\le\cv\le1$, so $\gini=\cv/2$ and $\mg=(1+\cv)/2$, and feasibility reduces to intersecting three intervals for $\cv$. This sorted-simplex method is complete only for the stated symmetric panel; it does not handle order-sensitive or calendar features.

\subsection{Serial correlation}

\begin{proposition}[Upper endpoint of serial correlation]\label{prop:serial}
For $m\ge3$ and non-uniform $x\in\Delta_m$, the serial correlation \eqref{eq:serial} satisfies $R\le\cos(2\pi/n)$ with $n=m+1$, and the bound is attained.
\end{proposition}

\begin{proof}
Let $z\in\R^m$ be the centred gap vector, $\mathbf 1^\top z=0$, $z\neq0$. Append a zero to obtain $\tilde z\in\R^n$, which also sums to zero. The adjacent-product sum of $\tilde z$ around the $n$-cycle equals $\sum_{i<m}z_iz_{i+1}$, because the appended zero contributes nothing, and $\|\tilde z\|=\|z\|$. So $R$ is a Rayleigh quotient of half the cycle adjacency matrix on its zero-sum subspace, whose largest eigenvalue is $\cos(2\pi/n)$ with eigenvectors spanned by $\cos(2\pi j/n)$ and $\sin(2\pi j/n)$. The vector $\tilde z_j=\sin(2\pi j/n)$, $j=1,\dots,n$, vanishes at $j=n$, so its first $m$ coordinates form a zero-sum $z$ attaining the bound. Adding a sufficiently small multiple of this $z$ to the uniform gaps keeps the gaps non-negative.
\end{proof}

Proposition~\ref{prop:serial} is the lag-one case of the range of the sample autocorrelation coefficient given by \citet[Lemma~3]{Kan2010}, which states $\hat\rho(1)\le\cos\{2\pi/(N+1)\}$ for a series of length $N$; here $N=m$, so $N+1=n$. We keep the short cycle-embedding proof because it also yields the attaining gap vector. Non-negativity does not restrict $R$ on its own, since any zero-sum direction can be scaled down around uniform gaps. Fixing $\cv$ fixes the scale, and then non-negativity binds. A count-dependent bound captures this.

\begin{proposition}[Serial correlation times squared CV]\label{prop:rc2}
For $x\in\Delta_m$ with $m\ge3$,
\[
R\,\cv^2=m\sum_{i=1}^{m-1}x_ix_{i+1}+x_1+x_m-\frac{m+1}{m}
\;\le\;\frac{(m+1)(m-3)}{4m},
\]
with equality at $x=\bigl(\tfrac{m+1}{2m},\tfrac{m-1}{2m},0,\dots,0\bigr)$.
\end{proposition}

\begin{proof}
The identity follows by expanding $\sum z_iz_{i+1}$ with $z_i=x_i-1/m$ and using $\sum z_i^2=\cv^2/m$. Let $f(x)=m\sum_{i<m}x_ix_{i+1}+x_1+x_m$ and take a maximiser of $f$ on $\Delta_m$ with the fewest positive coordinates. If two positive coordinates $x_i,x_j$ are not adjacent, moving mass $t$ from one to the other at fixed sum leaves $f$ affine in $t$, because $f$ has no $x_ix_j$ term; one end of the feasible range of $t$ gives at least the same value with smaller support, a contradiction. (This is the support-reduction argument of \citet{Motzkin1965} for quadratic forms over the simplex.) The support is therefore a single coordinate or an adjacent pair. A single coordinate gives $f\le1$. An interior pair with masses $p,1-p$ gives $f=mp(1-p)\le m/4$. An end pair, say $(x_1,x_2)$, gives $f=mp(1-p)+p$, maximised at $p=(m+1)/(2m)$ with value $(m+1)^2/(4m)$, which is at least both $m/4$ and $1$. Subtracting $(m+1)/m$ gives the bound and the attaining vector.
\end{proof}

The bound is sharp for every $m\ge3$; at $m=3$ it gives $R\le0$, consistent with the four-event curve below. An earlier version of this result, which the checker implements, used the valid but weaker even-$m$ bound $(m^2-4)/(4m)$ (for example $3/4$ instead of $5/16$ at five events). Every certificate produced with the weaker bound remains valid. A direct check of the saved targets found that the sharper bound, applied on its own to the alias-intersected CV band and the serial band, excludes no additional target in the primary or nine-count studies (\texttt{verification/prop6\_sharp\_bound\_impact.py}), so the reported classifications are unchanged.

For eight events ($m=7$) the bound is $8/7$, which excludes a high-CV, high-serial region without reference to acceleration. Related results fix the multiset of gaps instead: \citet{Hallin1992} give the orderings that maximise and minimise the adjacent-product sum, and \citet{Guo2017} use them to show that heavy-tailed gap distributions restrict the attainable memory coefficient as the sequence length grows. Proposition~\ref{prop:rc2} differs in holding exactly at finite $m$ over all gap vectors, with the dispersion entering through $\cv$. Dividing by a positive lower bound on $\cv^2$ gives an upper bound on $R$. In the checker, count-dependent enclosures $L<R<U$ are certified as follows. Let $A$ be the $m\times m$ path matrix with $1/2$ on the two adjacent off-diagonals and zero elsewhere, and let $B=\binom{I_{m-1}}{-\mathbf 1^\top}$ be a basis matrix of the zero-sum subspace, so every centred gap vector is $z=By$. Then $R=y^\top Hy/y^\top Gy$ with $H=B^\top AB$ and $G=B^\top B$ (the Gram matrix of the norm), and $L<R<U$ for every non-zero $y$ exactly when $H-LG$ and $UG-H$ are positive definite. Both conditions are verified by exact rational $LDL^\top$ factorisations with positive pivots; floating-point generalised eigenvalues only propose $L$ and $U$. The bounds hold for all gap vectors at the given count and are not specific to a gap box.

\subsection{Moments}

For five events, the four standardised gaps $z_i$ on the non-suppressed branch satisfy $\sum z_i=0$, $\sum z_i^2=4$, $\sum z_i^3=4S$ and $\sum z_i^4=4(K+3)$, where $S$ is skewness and $K$ excess kurtosis. Newton's identities give the monic polynomial
\begin{equation}\label{eq:newton}
p(z)=z^4-2z^2-\tfrac{4S}{3}z-(K+1)
\end{equation}
whose roots are the $z_i$. Given exact, unsuppressed moments, \eqref{eq:newton} recovers only the multiset of standardised gaps; rescaling to $d_i=\mu+\sigma z_i$ also uses the span and the standard deviation, and repeated roots reduce the number of distinct orders. At most $4!=24$ gap orders remain, each of which must be checked against the other features on the same timestamps. In a reconstruction exercise on all 389 entities with exactly five distinct timestamps in the Online Retail II data, inversion from the stored full-precision target vector alone (the source sequence was used only afterwards, for comparison) produced a production-verified witness for every target; among admissible orders the first that passed recomputation was returned. An independently implemented replay from the publisher's workbook reproduced all 389 witnesses, and for 387 of them every returned timestamp lies within one second of the corresponding source timestamp. Feasibility and unique recovery are different statements. We treat this as an identifiability observation, not a privacy result.

For $m$ observations the biased kurtosis $b_2$ satisfies $1\le b_2\le m-2+1/(m-1)$ \citep{Dalen1987}, and Pearson's inequality $b_2\ge b_1+1$ links it to skewness \citep{Pearson1916,Wilkins1944}. At five events ($m=4$) the non-suppressed excess kurtosis therefore lies in $[-2,-2/3]$, while the suppressed branch ($\sigma\le10^{-10}$ days) reports zero. Because $\sigma\le\sqrt3\,T/4$ at five events, the attainable set depends on the span: if $\sqrt3\,T/4\le10^{-10}$ days only zero is reported; if $T>4\times10^{-10}$ days (about 35 microseconds), every value in $[-2,-2/3]$ is attained by a shape with standardised gaps at least $-1$ and $\cv\le1$, and the range is $[-2,-2/3]\cup\{0\}$. All tested windows satisfy this condition by a wide margin. A requested excess kurtosis of $-0.3$ is then impossible, although it lies inside the naive interval $[-2,0]$.

For four events the moment and order geometry is a curve. If $z$ is the standardised middle gap, then $R=-z^2/3$ and $S=z^3-3z/2$ with $|z|\le\sqrt2$, subject to non-negativity of the gaps $\mu(1+\cv z_i)$, which removes parts of the curve when $\cv$ is large. On the non-suppressed branch, zero skewness therefore permits only $R=0$ or $R=-1/2$, not every correlation between them (see the four-event curves in Appendix~\ref{app:derivations}). The suppressed branch is different: skewness is reported as zero whenever $\sigma\le10^{-10}$ days, but $R$ is not suppressed, so a near-uniform four-event sequence (for example gaps of one day, one day plus one microsecond, and one day) reports $S=0$ with $R=-2/3$. With real-valued timestamps, sufficiently small departures from uniform gaps produce every $R\in[-2/3,0]$ while skewness is suppressed; at fixed nanosecond endpoints only finitely many sequences, and hence finitely many values of $R$, are attainable. The restriction therefore binds only when the rest of the request forces $\sigma>10^{-10}$ days. Because $\sigma=(T/m)\cv$, a lower CV bound $C_{\rm lo}$ guarantees this when $(T/m)C_{\rm lo}>10^{-10}$ days; a positive $C_{\rm lo}$ alone does not, if the span is small enough.

\subsection{Relative-week seasonality}

\begin{proposition}\label{prop:season}
Seasonality strength is at most $1/2$. For spans below 21 days it is identically zero.
\end{proposition}

\begin{proof}
Let $w\in\R^L$ be the centred weekly counts and $X_j$ its discrete Fourier transform. For real $w$, $|X_j|=|X_{L-j}|$. The selected index $j^*\in\{1,\dots,\lfloor L/2\rfloor-1\}$ and its mirror $L-j^*$ are distinct, so $\sum_j|X_j|\ge2|X_{j^*}|$. If $T<21$ days there are at most three weekly bins and the production branch returns zero.
\end{proof}

At fixed count and span the attainable seasonality values form a finite set, because the score depends only on the integer histogram over weekly bins. A finite catalogue of endpoint-compatible histograms therefore reduces seasonality to a finite search; a valid exclusion additionally needs the Fourier magnitudes, which involve roots of unity, to be compared with the target band with controlled numerical error. The checker's catalogue rules do this in exact arithmetic within declared catalogue limits (Appendix~\ref{app:derivations}); outside them it abstains, and another rule may still settle the target. For five events over 365 days there are 53 weekly bins, beyond the general rule's 16-bin limit; a sparse-histogram rule with its own limits (at most eight events, 128 bins and 200,000 histograms) encloses the score of all 26,235 endpoint-compatible histograms in exact rational arithmetic and gives seasonality at most $0.0600438715114$, which an independently implemented floating-point enumeration reproduced (0.060043871511) and which lies far below the lower limit $1/9-0.03\approx0.081$ of a target of $1/9\pm0.03$, so the margin exceeds any floating-point error by many orders of magnitude.

\begin{table}[!tbp]
\footnotesize
\caption{Novelty status of the exact results after a literature audit. ``Applies'' means the result follows directly from established mathematics, cited; ``extends'' means an established technique specialised to the production definitions; ``new'' means we have not found the statement in prior work.}\label{tab:novelty}
\begin{tabular*}{\textwidth}{@{\extracolsep\fill}lll}
\toprule
Result & Status & Basis \\
\midrule
Aliases (Prop.~\ref{prop:alias}) & Applies & Definitions \\
Gini--maximum-gap region (Thm.~\ref{thm:ginimax}) & Applies & Bounds $U_4$, $L_2$ of \citet{Kvalseth2015}; \citet{Marshall2011} \\
Non-nesting (Cor.~\ref{cor:nonnest}) & New & Theorem~\ref{thm:ginimax} \\
Gini--CV sandwich (Prop.~\ref{prop:sandwich}) & Extends & Upper: \citet{Barker1983}; lower: step decomposition \\
Sorted-simplex decision ($n\le5$) & Extends & Convex polytope projection \\
Serial upper endpoint (Prop.~\ref{prop:serial}) & Applies & \citet[Lemma~3]{Kan2010} \\
Sharp $R\cv^2$ bound (Prop.~\ref{prop:rc2}) & New & Support reduction \\
Moment recovery \eqref{eq:newton} & Applies & Newton's identities \\
Four-event skewness--serial curve & Applies & Direct algebra (Appendix~\ref{app:derivations}) \\
Kurtosis hole at five events & Applies & \citet{Dalen1987}; production branch \\
Seasonality $\le1/2$ (Prop.~\ref{prop:season}) & Applies & DFT symmetry; production branch \\
\botrule
\end{tabular*}
\end{table}

\section{A checker with three evidence classes}\label{sec:checker}

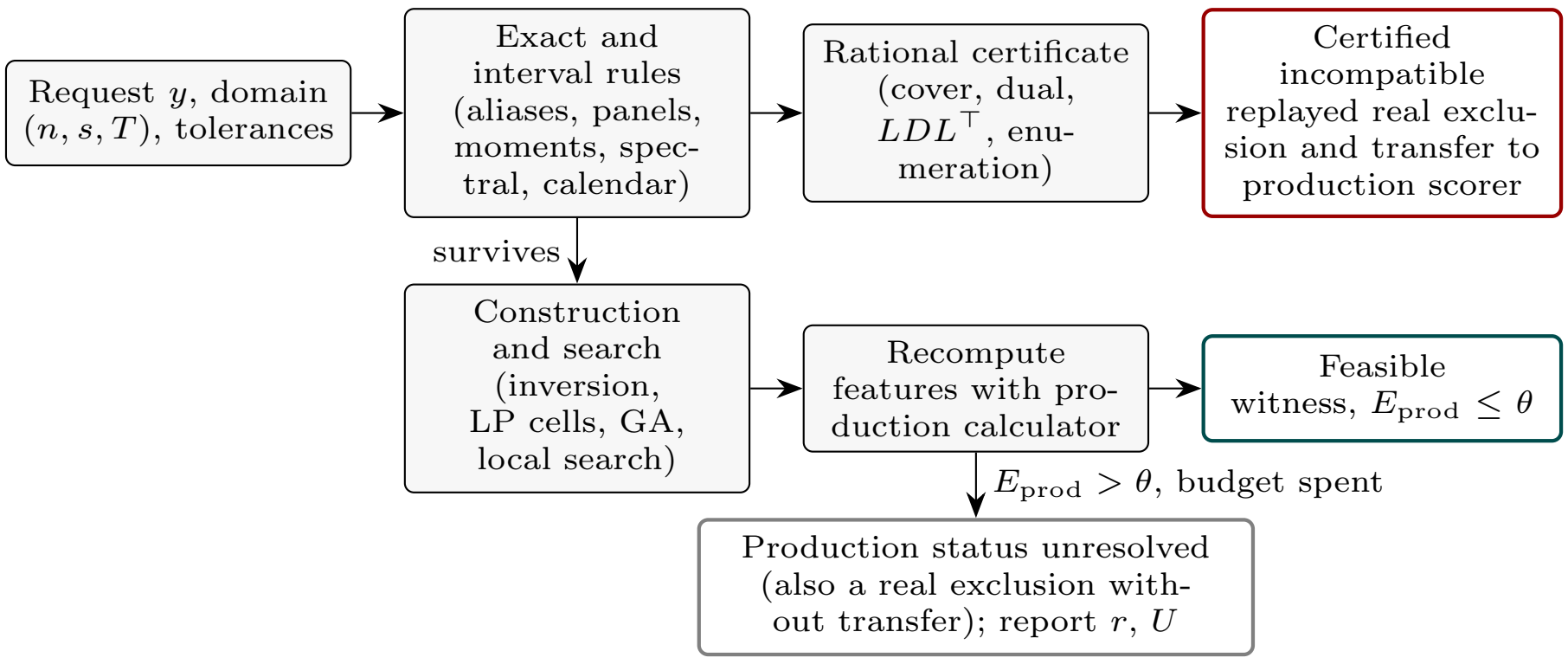
\begin{figure}[!tbp]
\centering
\begin{tikzpicture}[node distance=5mm and 4mm, every node/.style={font=\footnotesize},
  box/.style={draw, rounded corners=2pt, align=center, minimum height=8mm, text width=24mm, fill=gray!6},
  outc/.style={draw, rounded corners=2pt, align=center, minimum height=8mm, text width=25mm, thick},
  >={Stealth[length=2mm]}]
\node[box] (req) {Request $y$, domain $(n,s,T)$, tolerances};
\node[box, right=of req] (rule) {Exact and interval rules\\(aliases, panels, moments, spectral, calendar)};
\node[box, right=of rule] (cert) {Rational certificate\\(cover, dual, $LDL^\top$, enumeration)};
\node[box, below=of rule] (search) {Construction and search\\(inversion, LP cells, GA, local search)};
\node[box, right=of search] (verify) {Recompute features with production calculator};
\node[outc, right=of cert, draw=red!60!black] (inc) {Certified incompatible\\ replayed real exclusion and transfer to production scorer};
\node[outc, right=of verify, draw=teal!60!black] (feas) {Feasible\\ witness, $E_{\rm prod}\le\theta$};
\node[outc, below=of verify, draw=gray, text width=40mm] (unk) {Production status unresolved\\ (also a real exclusion without transfer); report $r$, $U$};
\draw[->] (req) -- (rule);
\draw[->] (rule) -- (cert);
\draw[->] (cert) -- (inc);
\draw[->] (rule) -- node[left]{survives} (search);
\draw[->] (search) -- (verify);
\draw[->] (verify) -- (feas);
\draw[->] (verify) -- node[right]{$E_{\rm prod}>\theta$, budget spent} (unk);
\end{tikzpicture}
\caption{Structure of the feasibility checker. Rules may only exclude; constructions may only propose. A request is classified feasible only after production recomputation. A rule's exclusion is a real exclusion after rational replay, and counts as certified incompatibility only with a transfer argument to the production scorer (established for the main study, Section~\ref{sec:domain}). A real exclusion may reach beyond $\theta$ while production status remains unresolved; a saved production witness decides production feasibility whenever one is available. Every anchor-consistent request is reported with the real exclusion radius $r$ ($r\le E^*_{\mathbb R}$) and the best production score $U$ ($U\ge E^*_{\rm prod}$). The threshold is $\theta=1+10^{-9}$ throughout.}\label{fig:checker}
\end{figure}

The full-vector checker accepts the 28 production keys, an integer count, the first timestamp $s$ and last timestamp $s+T$ (naive or UTC), the calculator origin $o$, a tolerance multiplier and computational budgets. The start is passed explicitly because the anchor $\max(0,s-o)$ cannot recover it when $s\le o$; a supplied time-to-first-event target that disagrees with the value implied by $s$ and $o$ is reported as an anchor contradiction. Small-count defaults follow Appendix~\ref{app:spec} (for example, serial correlation is zero below three gaps and seasonality is zero below three events). The checker returns one of the three classes of Definition~\ref{def:evidence} together with error bounds. Figure~\ref{fig:checker} shows its structure. No single method decides every target; the checker is a practical partial decision procedure whose outputs carry explicit evidence.

\paragraph{Exclusion rules.} Fixed-anchor checks enforce count, endpoints and dependent anchors. Alias interval checks intersect the CV intervals implied by standard deviation, CV, clustering, burstiness and regularity (Proposition~\ref{prop:alias}). Exact gap-panel rules implement Theorem~\ref{thm:ginimax} and the sorted-simplex method. Moment and spectral rules implement finite-count moment ranges, Pearson and moment-matrix inequalities and the serial bounds of Propositions~\ref{prop:serial} and~\ref{prop:rc2}. Calendar rules intersect integer histogram, mode, occupancy and proportion requirements, and couple them to continuous gap geometry through prefix bounds: for the sum $P_j$ of the first $j$ normalised gaps,
\begin{equation}\label{eq:prefix}
\left|P_j-\tfrac jm\right|\le\min\!\left(\gini,\;\cv\sqrt{j(m-j)}/m\right).
\end{equation}
Weekly rules use rational Fourier catalogues and compulsory endpoint occupancy. Each rule may only exclude. A surviving calendar allocation, histogram or box is a relaxation, never a witness.

\paragraph{Certificates.} Accepted certificate types are exact rational face enumeration, complete covering trees from interval branch and bound \citep{Moore2009}, rational positive-definiteness checks, exhaustive integer calendar enumeration and rationally validated dual bounds. For example, for gaps in $\Delta_m$ with necessary constraints $Ax\le b$, any $y\le0$ and scalar $\nu$ give the linear lower bound $c^\top x\ge y^\top b+\nu+\sum_j\min(0,c_j-(A^\top y)_j-\nu)$, and any rational tangent $v$ gives $\|x\|^2\ge2v^\top x-\|v\|^2$. Numerical solvers propose $y$, $\nu$ and $v$; the exact residual term makes the bound valid whether or not the solver converged. A separate verifier replays the arithmetic, the assumptions, the retained-metric dependencies and, for trees, the coverage of every branch. Regression tests include tampered and incomplete certificates, which must be rejected.

\paragraph{Construction and search.} Witness proposals come from moment inversion \eqref{eq:newton}, endpoint interpolation in exact panels, linear programmes over calendar and weekly cells, permutations of algebraically constructed gap vectors, an adaptive genetic algorithm and local search. Every proposal is converted to nanosecond timestamps and recomputed by the production calculator before acceptance. A failed proposal, a stalled search or an exhausted budget yields unknown, never incompatible.

\paragraph{Error bounds.} For every request, the best production score among all scored candidates (including the 32 donors) is $U$, and the largest radius whose closed real error ball is excluded by a replayed certificate is $r$. Three quantities must be kept apart: the nominal radii of the ladder ($0.25,0.5,\dots,2,3,4$ and $1.999999$), the radius $\rho$ actually passed to the certifier and verifier, and the cutoff $\theta$. In the original runs $\rho$ equalled the nominal radius, so a printed $r=1$ means a replayed exclusion of the closed radius-one ball with every interval widened by its rule guard; the threshold audit of Section~\ref{sec:empirical} re-certified the main-study cases with $r=1$ at $\rho=1+10^{-9}$ and $1+10^{-6}$. In the original runs a replayed exclusion of the guarded radius-one ball promoted an unresolved request to incompatible (the historical rule); for the main study the audit re-certified every such exclusion at radius $1+10^{-6}$, where the transfer argument of Section~\ref{sec:domain} applies. The bounds stage runs once for every request after its provisional classification, as in Algorithm~\ref{alg:checker}. Reporting $[r,U]$ separates unresolved classification from unresolved optimisation. Target 9 of the repair table in Section~\ref{sec:repair}, with $[0,1.898]$, is unknown: neither a witness nor an exclusion at radius one is available. For target 90 the real certificate reaches radius 1.999999 and a production candidate with one categorical mismatch scores 2; these bound different quantities, so they do not bracket a single optimum.

\begin{algorithm}[t]
\caption{Full-vector classification of one request (schematic). Lines marked as the historical rule reproduce the original runs.}\label{alg:checker}
\footnotesize
\begin{algorithmic}[1]
\Require request $y$ (28 keys), count $n$, start $s$, end $s+T$, origin $o$, tolerances, budgets
\If{the anchors (count, span, rate, mean gap, time to first event) contradict $(n,s,T,o)$} \Return \textsc{Incompatible} with an anchor certificate; no admissible sequence exists, so no $[r,U]$ is reported \EndIf
\State status $\gets$ \textsc{Unknown}
\ForAll{exclusion rules, in a fixed precedence order (aliases, exact gap panels, moments and serial bounds, calendar and weekly rules, interval covering), at radius one with every interval widened by its rule guard (historical rule)}
  \If{the rule applies to the active keys and its relaxation is empty}
     \State store the certificate (rule identifier, rational data, active keys used, branch assumptions) and replay it with the verifier
     \If{the replay succeeds} status $\gets$ \textsc{Incompatible}; \textbf{break} \EndIf
  \EndIf
\EndFor
\If{status $=$ \textsc{Unknown}}
  \State propose candidates (moment inversion, exact-panel interpolation, calendar LPs, permutations, adaptive GA, local search) within the budget
  \ForAll{candidates $t$} round $t$ to nanoseconds; recompute $F(t)$ with the production calculator
    \If{$E_{\rm prod}(t;y)\le\theta$} store $t$ as a witness; status $\gets$ \textsc{Feasible}; \textbf{break}\EndIf
  \EndFor
\EndIf
\State \emph{bounds stage (every request):} $U\gets$ smallest $E_{\rm prod}$ over all scored candidates and donors
\ForAll{ladder radii $\rho<U$} attempt to exclude the closed real ball of radius $\rho$ (half-widths scaled by $\rho$, guards added, modes and occupied-label counts enforced only for $\rho<2$); replay any certificate \EndFor
\State $r\gets$ largest $\rho$ with a replayed exclusion (0 if none)
\If{status $=$ \textsc{Unknown} and $r\ge1$ (guarded radius-one ball excluded; historical rule)} status $\gets$ \textsc{Incompatible} \EndIf
\State \emph{transfer:} an \textsc{Incompatible} status is a production verdict only if every sequence with $E_{\rm prod}\le\theta$ lies in an excluded ball (shown for the main study at $\rho\ge1+10^{-6}$); otherwise report it as a real exclusion
\If{status $\ne$ \textsc{Feasible} and $U\le\theta$} status $\gets$ \textsc{Feasible}: report the saved candidate as a production witness and retain any real exclusion separately \EndIf
\State \Return status and $[r,U]$
\end{algorithmic}
\end{algorithm}

Algorithm~\ref{alg:checker} summarises the control flow. A certificate leaf records the box or allocation it covers, the rule and the rational inequality that empties it; a tree certificate also records its splitting variables so that the verifier can check that the leaves cover the root box. The verifier trusts only exact rational arithmetic, the stated rule definitions and the production calculator. When a feature is deleted, a certificate is reused only if none of its leaves depends on the deleted key, directly or through an alias contraction; otherwise the deleted problem is rechecked.

\paragraph{Validation.} The following validation exercises test the implementation on saved examples; they support, but do not replace, the soundness arguments for the individual rules. They covered 1,440 known-feasible cases, 72 cases just inside a boundary, 24 constructed cases just outside a CV boundary and 70 exhaustive-grid witnesses. No feasible control was excluded and every constructed outside-boundary case received a replayed certificate. In the context study of Appendix~\ref{app:supp}, 6,406,856 same-context witness--exclusion comparisons found no contradiction. The independently implemented checks are the separate exact-rational proofs written for this paper (Section~\ref{sec:calendar} and the \texttt{verification} folder of the replication package).

\section{Structural findings}\label{sec:structure}

The examples in this section are chosen to explain mechanisms. Cases selected for incompatibility do not estimate prevalence.

\subsection{A pairwise-feasible, count-dependent triplet}\label{sec:triplet}

Target 1113 requests, over a fixed 60-day span,
\[
\cv=1.09349,\quad R=0.01048,\quad \acc=3.47020
\]
(rounded here; the exact binary64 inputs are in the replication package), with tolerances $0.05$ on $\cv$ and $R$ and $0.1$ on $|\log\acc-\log\acc^{\mathrm{target}}|$. At five events, a rational covering proof excludes the complete non-negative four-gap simplex. Each of the three pairs has a five-event witness with integer-day gaps (Table~\ref{tab:intro}) whose largest retained residuals are approximately 0.124, 0.086 and 0.187, so the triplet is an inclusion-minimal real conflict (Definition~\ref{def:minimal}). With the same values and tolerances, verified witnesses exist at 10, 20 and 40 events. Target 923 ($\cv=1.11774$, $R=0.24403$, $\acc=3.74542$) was constructed independently and shows the same pattern.

\begin{proposition}[Local independence]\label{prop:jac}
At five events with normalised gaps $(1/10,1/5,3/10,2/5)$ over 60 days, neither acceleration floor nor clip is active, and the Jacobian of $(\cv^2,R,\acc)$ with respect to $(x_1,x_2,x_3)$ (with $x_4=1-x_1-x_2-x_3$) is
\[
J=\begin{pmatrix}-12/5&-8/5&-4/5\\ 1&-1&2\\ 120/49&15/49&0\end{pmatrix},\qquad \det J=-\tfrac{60}{7}.
\]
\end{proposition}

By the inverse function theorem, the image of the three statistics is locally open near this sequence. The five-event incompatibility of targets 1113 and 923 cannot therefore be explained by counting equations against free coordinates: there are three statistics and three free coordinates, and near this sequence they are locally independent. The obstruction is the global shape of the attainable image, bounded by non-negativity of gaps and by the ordering that acceleration imposes.

\subsection{A calendar-allocation triplet at ordinary tolerances}\label{sec:calendar}

Consider five events with endpoints 5 October 2026 at 12:00 (a Monday) and 4 December 2026 at 12:00 (a Friday), and the request
\[
\gini=0.7481\pm0.02,\quad \acc=0.9216\ (\log\text{-tolerance }0.1),\quad H_{\mathrm{dow}}=0.4883\pm0.03,
\]
where $H_{\mathrm{dow}}$ is weekday entropy (exact requested values are $0.7481294718$, $0.921625784$ and $0.4883424549$). Table~\ref{tab:calpairs} shows that every pair is attainable. The triplet is not, for a reason that can be stated in five steps.

\begin{enumerate}
\item High Gini forces a dominant gap. The lower Gini limit is $0.7281294718$. For $\mg>1/2$ the upper envelope of Theorem~\ref{thm:ginimax} is $(1+2\mg)/4$, so $\mg\ge0.9562589436$, leaving at most $2.6245$ days for the other three gaps. (All numerical limits in this proof are the unrounded ones, rounded outward.)
\item The acceleration interval forces the dominant gap into the middle position $d_2$, which \eqref{eq:acc} excludes from both half-spans. A dominant gap in either half would drive the ratio to its clip at 10 or 0.1.
\item The half-spans $D_1=t_2-t_1$ and $D_2=t_5-t_3$ share at most 2.6245 days, and the acceleration interval bounds $\max(D_1,0.1)/\max(D_2,0.1)$ between $0.55594766$ and $0.67903601$. Together these give $D_1<1.0614$ days and $D_2<1.6868$ days, so $t_2$ falls before Tuesday 13:29 and $t_3$ after Wednesday 19:31. The first two events can therefore fall only on Monday or Tuesday, and the last three only on Wednesday, Thursday or Friday.
\item The entropy interval admits only a $(3,1,1)$ weekday histogram. Of the 12 chronological allocations compatible with step 3, exactly one has this histogram: one Monday, one Tuesday and three Fridays.
\item In that allocation the second event is on Tuesday, so the first half-span $t_2-t_1$ is at least half a day (from Monday noon to the start of Tuesday). The third and fourth events lie on the final Friday, between its start and the final event at noon, so the second half-span $t_5-t_3$ is at most half a day. By \eqref{eq:acc}, $\acc\ge1.5\times0.5/0.5=1.5$ (more if the $0.1$-day floor binds), above the upper tolerance limit $0.921625784\,e^{0.1}<1.0186$.
\end{enumerate}
The argument uses the endpoint labels and, decisively, the time of day of the endpoints, not any intrinsic property of entropy. Shifting every timestamp by a whole number of days permutes the weekday labels and preserves all gaps, the acceleration and the weekday entropy, so the exclusion holds for every such rotation; the source study's control runs confirm that all seven weekday translations pass the same proof. Changing the clock time can reverse the verdict. Keep the same dates but move both endpoints from noon to 22:00: gaps of 3, 1,432, 2 and 3 hours give events on Monday 22:00, Tuesday 01:00 and Friday 17:00, 19:00 and 22:00, with $\gini=0.744792$, $\acc=0.900000$ and $H_{\mathrm{dow}}=0.488342$, all within tolerance (largest residual 0.237). Step 5 fails because the Tuesday event can now be only two hours after the start, while the final Friday offers 22 hours. An independently implemented interval branch-and-bound proof with 1,921 nodes, which does not use the argument above, also excludes the triplet, and so does a separate exact-rational covering proof written for this paper (\texttt{verification/calendar\_triplet\_check.py}).

\begin{table}[!tbp]
\caption{Witnesses for each pair of the calendar-allocation triplet (noon endpoints). Each row omits one requirement; the worst retained residual is the maximum normalised residual over the two retained features. The acceleration--entropy witness has timestamps 5 Oct 12:00, 26 Oct 02:15:13.940904754, 2 Nov 04:48:31.756050621, 15 Nov 06:39:21.402778031 and 4 Dec 12:00 (2026); all three witnesses' timestamps are in the replication package.}\label{tab:calpairs}
\begin{tabular*}{\textwidth}{@{\extracolsep\fill}lrrrr}
\toprule
Omitted & Clumpiness & Acceleration & Weekday entropy & Worst retained residual \\
\midrule
Clumpiness & 0.194200296 & 0.956384475 & 0.488342455 & 0.370 \\
Weekday entropy & 0.740642142 & 0.921625626 & 0.542121726 & 0.374 \\
Acceleration & 0.745282012 & 10 & 0.488342455 & 0.142 \\
\botrule
\end{tabular*}
\end{table}

\subsection{Calendar conflicts that more events do not repair}

Target 586 fixes the window from 18 March 2011 at 14:10 to 17 May 2011 at 14:10 (60 days) and requests April as the modal month together with $\acc=0.1$. At five events, the fixed endpoints force March and May to appear, and the chronological tie rule means that the allocation $(2,2,1)$ gives the mode to March. The only month allocations with an April mode are $(1,2,2)$ and $(1,3,1)$, and in both the second and third events fall on or after 1 April. With $\delta$ the elapsed time from the start to 1 April, the first half-span is at least $\delta$ and the second at most $60-\delta$, so $\acc\ge1.5\,\delta/(60-\delta)\approx0.432$, whereas the tolerance admits at most $0.1e^{0.1}\approx0.1105$. Enumerating every month allocation that sums to $n$, with the endpoint and tie constraints, excludes the pair at 5, 10, 20 and 40 events. Each feature alone has a five-event witness, so the pair is inclusion-minimal.

Target 682 (a 60-day window from 20 October 2011 at 11:10 to 19 December 2011 at 11:10, November mode; full-precision inputs in the replication package) adds the maximum gap. At five events the admissible month allocations confine the middle gap to November, so it is at most $1/2$ of the span; the acceleration tolerance caps the first- and second-half internal gap sums at $0.5156$ and $0.5344$. Every gap is therefore below $0.5344$, while the requested maximum gap exceeds $0.6418$. Pair witnesses and exclusions make this an inclusion-minimal triplet at all four tested counts. These cases rule out the claim that adding events generally cures incompatibility.

\subsection{Calendar coupling separates near misses}

Two six-event requests over the 52.015-day window from 7 June 2010 at 12:02 to 29 July 2010 at 12:24, with ordinary tolerances, illustrate why marginal reasoning is not enough. Both entropy bands admit only the weekday histogram $(2,1,1,1,1)$, whose entropy is $0.802046$. The second request (weekday entropy $0.827087$, Gini zero, CV zero) is met by near-uniform gaps of about 10.4 days (CV $0.036$, Gini $0.019$), a production witness with error $0.968$. The first (weekday entropy $0.8$, Gini zero, CV $0.1$) is much more constrained than it looks. At six events Proposition~\ref{prop:sandwich} gives $\gini\ge0.4\cv$, so $\gini\le0.02$ and $\cv\ge0.05$ can hold together only at $\gini=0.02$, $\cv=0.05$, up to the scorer's $10^{-9}$ allowance; equality forces one gap to differ from four equal ones. A rational calendar-cell energy certificate (66 nodes in the audited run) shows that no sequence of this near-boundary form places its events in a $(2,1,1,1,1)$ weekday pattern within the window. Both requests survived marginal bounds and numerical search; only coupling integer label occupancy with continuous gap positions distinguished them.

\subsection{Independent rounding can make a coherent request infeasible}\label{sec:rounding}

Proposition~\ref{prop:alias} implies that rounding aliased coordinates independently can produce disjoint implied CV intervals even when every rounded value is individually plausible. We took the 288 coherent controls of the pilot study (Section~\ref{sec:repair}), each computed from an actual sequence, and rounded every continuous non-anchor value to two, three and four decimal places in the feature's own units, applied to the raw value before any log transform of the error. Rounding is round-half-to-even applied to the shortest decimal representation of each binary64 value (Python \texttt{Decimal(str(x)).quantize}); anchors and categorical targets were kept exact. Of the 14,688 rounded values, 39 were exact midpoints, all of them weekend shares, outside-hours shares or seasonality strengths, in 29 of the 864 conditions. The tie rule can matter in principle: a source weekend share of $5/40$ rounds to 0.12 or 0.13, and a candidate with share $3/40$ then has residual 0.9 or 1.1. We therefore rescored the 29 affected conditions with every midpoint rounded half-up and then half-down. In this experiment each of these verdicts rests on the source sequence (25 witnesses) or on a CV-alias certificate that uses no midpoint coordinate (4 exclusions), and none of the 58 alternative-rule rescorings changed a verdict (\texttt{verification/rounding\_tie\_audit.py}). Treating each rounded value as a point request with the ordinary tolerances of Table~\ref{tab:tol}, 452 of the 864 conditions had witnesses, 366 had a replayed real exclusion (historical rule; Section~\ref{sec:domain}) and 46 were unknown. When each rounded value was instead read as its half-unit rounding interval (with no additional tolerance), every one of the 864 requests retained its source sequence as a witness, as it must by construction; the empirical finding is how often the point-centred requests failed. Every one of the 366 exclusions is an alias conflict: the CV intervals implied by the rounded CV, standard deviation and clustering are disjoint. At four decimal places in a 17-minute window, all 24 five-event and all 24 ten-event point requests were feasible, but 14 of the 24 forty-event requests had a real exclusion: the absolute standard-deviation tolerance shrinks with the mean gap, so this is a high-count precision mechanism. In physical units, at 40 events over 17 minutes the mean gap is 26.2 seconds and the standard-deviation tolerance $0.05\mu$ is 1.31 seconds, whereas half a unit in the fourth decimal place of a day is 4.32 seconds. The lesson concerns semantics: a rounded number that stands for an interval should not silently become an exact central requirement.

\section{Controlled full-vector study}\label{sec:empirical}

\subsection{Design}

After the checker had been developed on a separate pilot, a new protocol was frozen on 9 October 2026, before any of its outcomes were generated. It used 64 source blocks with distinct monthly anchor dates between 2020 and 2029 (seed 2026102901). Each block has 32 \emph{donor streams} of independent gamma draws, with concentration cycling through 0.3, 1 and 5 across blocks. For each count $n$ and window, normalising the first $n-1$ draws of a stream gives a symmetric Dirichlet gap vector and hence a coherent timestamp sequence, the \emph{donor sequence}; a block therefore shares 32 streams across conditions but has a different set of 32 donor sequences in each count and window. Donors are synthetic; no public event log informed their parameters or anchor dates. A \emph{remixed} request starts from the full 28-feature vector of a base donor and replaces the features of a randomly ordered, nested selection of feature families (gap, ordering, hour, weekday, month and seasonality) with the corresponding features of other donors on the same window and count. Counts $n\in\{5,10,20,40\}$ were crossed with three regimes (a 17-minute window within one hour, a 17-minute window across a month boundary, and a 60-day window) and three remix levels (0, 2 and 6 families), with one draw per cell, giving $64\times4\times3\times3=2{,}304$ requests. The gamma draws (used as prefixes across counts), family orders and donor selectors are shared within a block, which pairs the conditions while inducing count-specific donor marginals. Duplicate or unchanged remixes were possible when a replaced family took the same values in the donor; they were kept. All 28 constraints are imposed throughout; remixing changes the requested values, not the number of constraints. Remix level 0 gives coherent controls, which are excluded from substantive contrasts and used for validation. Every request received the same screening budget: the 32 donors as candidates, the full rule set, a calendar MILP limited to 0.25 seconds, an adaptive genetic algorithm (population 256 growing to 1,024, three fixed seeds, at most 800 generations, 80 stagnant generations, three seconds in total) and 0.5 seconds of rational interval exclusion for unresolved cases.

\subsection{Classifications}

\begin{figure}[!tbp]
\centering
\includegraphics[width=\textwidth]{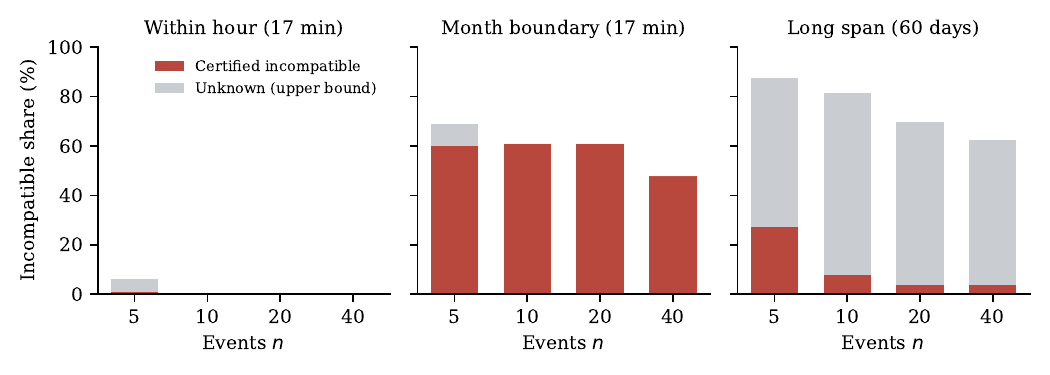}
\caption{Main full-vector study. Red bars are certified incompatible shares; grey segments show the width added by counting every unknown as incompatible, so the top of each bar is the upper bound. Each bar summarises 128 non-control requests.}\label{fig:indep}
\end{figure}

All 768 coherent controls had a witness. Because the base donor is among the 32 candidates, this is an end-to-end check of screening and rescoring, not an estimate of recovery when the generating sequence is withheld. Of the 1,536 donor-mixed requests, 838 had a witness, 350 were certified incompatible and 348 remained unresolved, so the incompatible share of these remixed requests lies between 22.8\% and 45.4\% in the realised design. The interval has two readings, both established here. At the study cutoff $\theta$ it bounds the share with no real-valued solution, because every witness has real error at most $1+9\times10^{-16}<\theta$ and every exclusion covers the real ball of radius $1+10^{-6}$; and it bounds the share with no nanosecond sequence that passes the production scorer, by the transfer argument of Section~\ref{sec:domain}. This share describes the donor construction, not real requests. The unresolved requests are concentrated in the long windows (330 of 348). For 323 of these 330 no rule excluded even the ball of radius 0.25 ($r=0$), and the best production score was below $1.5$ for 105 of the 330 (32\%), with median 2. These figures do not apportion the unresolved cases between the exclusion rules and search, because a feasible request can also combine a failed exclusion with a near miss. Short month-boundary windows contain only two calendar label cells, so the two-cell enumeration that settles most of them does not apply over 60 days, where events can fall in many hour, weekday and month cells; the seasonality catalogue's 16-bin cap is not the limit, since a 60-day span has nine relative-week bins (Appendix~\ref{app:spec}). The 2,304 requests are not independent observations: they share 64 source blocks and are paired across conditions, so the bootstrap envelopes reported below for count contrasts, achieved errors and the ordering study resample whole blocks, and the Hoeffding envelopes treat blocks as the independent units. The audit recalculated all 2,304 retained candidates and replayed 339 certificates produced by the initial rules and 1,478 error-bound certificates; 11 incompatible classifications rest only on an error-bound certificate at radius one, which accounts for the difference between 339 and 350. The first decisive rule was a two-cell calendar enumeration for 294 exclusions, a month-mode acceleration bound for 37, an acceleration--variance relaxation for 7, a month-mode gap--acceleration bound for 1 and rational simplex branch and bound for the 11 radius-one cases (at most 215 nodes). The run took 1,046 seconds of wall time on two worker processes of an eight-core desktop processor; the median time per request was 0.10 seconds for requests with a witness, 0.25 seconds for certified exclusions and 4.1 seconds for unresolved requests, which exhaust the search budget. Replaying all 1,731 certificates behind the 350 exclusions (the 339 initial-rule certificates and 1,392 error-ball certificates) takes about 13 seconds; the audit's other 86 error-bound certificates belong to 74 requests with a witness and 12 unresolved requests, which gives the audit total of $339+1{,}478=1{,}817$. Table~\ref{tab:indep} and Figure~\ref{fig:indep} give the substantive cells.

\paragraph{Threshold audit.} The published counts use the production cutoff $E_{\rm prod}\le\theta$. Of the 1,606 requests with a witness, 32 have a retained production score in $(1,1+9\times10^{-16}]$ and so needed the floating-point allowance. None is a coherent control: 15 are long-span requests with 20 events, 12 are long-span requests with 40 events and 5 are month-boundary requests with 20 events (\texttt{verification/witness\_allowance\_count.py}). Applying a cutoff of 1 to the retained production scores leaves 806 remixed requests with a passing witness, 350 with an exclusion and 380 unresolved. The upper end of the incompatible share increases from 45.4\% to 47.5\%, and neither month-boundary cell in the primary five-versus-forty contrast changes. This is a sensitivity exercise on the saved scores. It does not decide whether a saved sequence meets the request in exact arithmetic or whether another sequence could; evaluated exactly, 8 of the 32 saved sequences have real error below one and 24 have real error in $(1,1+9\times10^{-16}]$, in every case because an outside-working-hours or weekend share lies at the edge of its tolerance band (\texttt{verification/real\_score\_enclosure.py}). On the exclusion side, 334 of the 350 exclusions already had replayed certificates at a nominal radius of at least 1.25. The remaining 16 had $r=1$; re-running the frozen certifier with radius $1+10^{-9}$ and then $1+10^{-6}$ passed to it excluded both balls for all 16 by the same rules, and every certificate replayed (\texttt{verification/allowance\_audit.py}). Every main-study exclusion therefore covers the closed real error ball of radius at least $1+10^{-6}$, and by the bound in Section~\ref{sec:domain} no nanosecond sequence passes the production scorer for any of them; no reported classification changes.

\begin{table}[!tbp]
\caption{Main full-vector study: classifications of the 128 non-control requests (64 blocks $\times$ remix levels 2 and 6) in each regime and count cell. The last column gives finite-design bounds: certified incompatible, and certified incompatible plus unknown, as shares of 128.}\label{tab:indep}
\begin{tabular*}{\textwidth}{@{\extracolsep\fill}lrrrrr}
\toprule
Regime & $n$ & Feasible & Incompatible & Unknown & Incompatible share bounds \\
\midrule
\multirow{4}{*}{Within hour} & 5 & 120 & 1 & 7 & [0.008, 0.063]\\
 & 10 & 128 & 0 & 0 & [0, 0]\\
 & 20 & 128 & 0 & 0 & [0, 0]\\
 & 40 & 128 & 0 & 0 & [0, 0]\\
\midrule
\multirow{4}{*}{Month boundary} & 5 & 40 & 77 & 11 & [0.602, 0.688]\\
 & 10 & 50 & 78 & 0 & [0.609, 0.609]\\
 & 20 & 50 & 78 & 0 & [0.609, 0.609]\\
 & 40 & 67 & 61 & 0 & [0.477, 0.477]\\
\midrule
\multirow{4}{*}{Long span} & 5 & 16 & 35 & 77 & [0.273, 0.875]\\
 & 10 & 24 & 10 & 94 & [0.078, 0.813]\\
 & 20 & 39 & 5 & 84 & [0.039, 0.695]\\
 & 40 & 48 & 5 & 75 & [0.039, 0.625]\\
\botrule
\end{tabular*}
\end{table}

\subsection{Primary count contrast}

The primary contrast is five minus forty events, averaging remix levels 2 and 6 equally within each regime. For each block $b$ and regime, let $L_b$ and $U_b$ be the lower and upper bounds on the paired block difference, obtained by treating every unknown as compatible or as incompatible in the direction that minimises or maximises the difference. The finite-design bounds are the block means $\bar L$ and $\bar U$. The sampling envelope comes from a bootstrap that resamples whole blocks within Dirichlet-concentration strata (10,000 draws, seed 2026102902), takes the $\alpha/6$ quantile of the resampled $\bar L$ and the $1-\alpha/6$ quantile of the resampled $\bar U$ with $\alpha=0.05$, and so adjusts the six tails of the three regime contrasts. Resampling blocks also resamples their calendar dates, whereas the inference of interest holds the 64 dates fixed, so we use this only as an approximate envelope showing sensitivity to resampling the observed blocks. The formal statement uses Hoeffding's inequality for the paired block differences, which lie in $[-1,1]$: conditional on the 64 fixed windows and assuming donor draws independent across blocks, expanding $[\bar L,\bar U]$ by $\sqrt{2\log(6/0.05)/64}=0.387$ gives simultaneous coverage of at least 95\% for the three mean contrasts. Table~\ref{tab:contrast} reports all three.

\begin{table}[!tbp]
\caption{Primary contrast: incompatible share at five minus forty events.}\label{tab:contrast}
\begin{tabular*}{\textwidth}{@{\extracolsep\fill}llll}
\toprule
Regime & Finite-design bounds & Adjusted bootstrap envelope & Hoeffding envelope \\
\midrule
Within hour & [0.00781, 0.06250] & [0, 0.125] & [$-$0.37898, 0.44929]\\
Month boundary & [0.12500, 0.21094] & [0.00781, 0.34375] & [$-$0.26179, 0.59773]\\
Long span & [$-$0.35156, 0.83594] & [$-$0.49219, 0.92188] & [$-$0.73836, 1]\\
\botrule
\end{tabular*}
\end{table}

At the month boundary the five-minus-forty difference in incompatible share is 12.50 to 21.09 percentage points for the realised requests; the approximate bootstrap envelope ($+0.78$ to $+34.38$ points) excludes zero, but the Hoeffding envelope ($-26.18$ to $+59.77$ points) includes it, so we do not claim a count effect beyond this construction. Count-specific donor marginals, attainable statistics and some absolute tolerances all change with count, so this is a comparison under the paired target-generation protocol, not an isolated effect of the number of events. For long windows the finite-design difference ranges from $-35.16$ to $+83.59$ points. The protocol declared precision targets of finite-design width at most 0.20 and adjusted bootstrap envelope width at most 0.40. They were met within the hour and at the month boundary (bootstrap width 0.336; the Hoeffding width there is 0.860) but not for the long span, where 152 classifications in the contrasted cells remain unknown. At the fixed design size at least 127 of them would have to be resolved to meet the 0.20 width target; additional blocks would change the sampling precision and could change the unknown fraction, but cannot by themselves remove existing unresolved cases. We report the long-span contrast as completed but inconclusive. The month-boundary contrast is positive for these remixed requests. Corollary~\ref{cor:nonnest} and Section~\ref{sec:triplet} separately show that changing the count can admit or exclude a fixed request; here the donor targets themselves change with count, so this study does not show that on its own, and it leaves a general low-count penalty unresolved.

\subsection{Achieved versus optimal error}\label{sec:achieved}

Table~\ref{tab:achieved} contrasts two estimands. The mean achieved error under the fixed search was 0.725 higher at five events than at forty in the month-boundary windows and 1.633 higher in the long windows, and slightly lower ($-0.126$) within the hour: search achieved lower errors at forty events in two of three settings. The bounds on the difference in \emph{minimum achievable} error, built from each request's real exclusion radius and the certified real upper bound of its saved candidate, include zero in every regime. An interval containing zero also allows meaningful differences in either direction, so these results leave the contributions of search performance and intrinsic request difficulty unresolved. An exploratory sign analysis, added after the primary runs, found positive long-span achieved-error differences in 54 of 64 blocks (Holm-adjusted exact sign $p\approx6\times10^{-8}$); it tests directional consistency of achieved error, not optimal error. Achieved error and minimum achievable error are therefore distinct quantities, and benchmarks that report only achieved error cannot separate search difficulty from incompatibility.

\begin{table}[!tbp]
\caption{Five minus forty events: mean achieved error versus bounds on the difference in minimum achievable error. The last column bounds the difference in mean real optimum $E^*_{\mathbb R}$: it combines each request's replayed real exclusion radius $r\le E^*_{\mathbb R}$ with the certified real upper bound $U_{\mathbb R}$ of its saved candidate (Section~\ref{sec:domain}), computed in exact rational arithmetic and rounded outward to five decimals (\texttt{verification/table10\_real\_bounds.py}). Bootstrap envelopes are adjusted over the three regimes as in Table~\ref{tab:contrast}.}\label{tab:achieved}
\begin{tabular*}{\textwidth}{@{\extracolsep\fill}lrll}
\toprule
Regime & Mean achieved diff. & Adjusted bootstrap & Bounds, minimum-error diff. \\
\midrule
Within hour & $-$0.12613 & [$-$0.23846, 0.00014] & [$-$0.55836, 0.44005]\\
Month boundary & 0.72536 & [0.32404, 1.15982] & [$-$0.33610, 1.27826]\\
Long span & 1.63341 & [1.10903, 2.23660] & [$-$1.02287, 3.03715]\\
\botrule
\end{tabular*}
\end{table}

\subsection{Nine-count robustness}

\begin{figure}[!tbp]
\centering
\includegraphics[width=\textwidth]{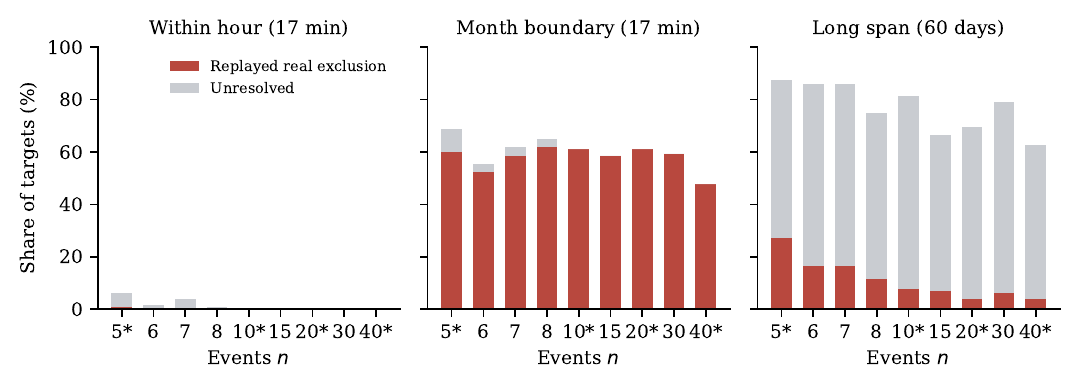}
\caption{Nine-count robustness: share of the 128 non-control targets per bar with a replayed real exclusion (red) and with unresolved status (grey); the top of a bar is the share assigned either outcome. Counts marked * are the main-study cells covered by the audit and transfer argument; for the other five counts the outcomes follow the historical rule and the upper edge is descriptive.}\label{fig:nine}
\end{figure}

Counts 6, 7, 8, 15 and 30 added 2,880 targets with the same blocks and paired construction: 1,986 feasible, 446 incompatible and 448 unknown; for these five counts, as for the pilot, ``incompatible'' counts replayed real exclusions under the historical guarded radius-one rule, and production incompatibility is not claimed (Section~\ref{sec:domain}). The nine-count grid therefore contains 5,184 targets (3,592 feasible, 796 incompatible, 796 unknown); it includes the four original counts, so these totals overlap the primary study and should not be added to it. Figure~\ref{fig:nine} shows, for each cell, the share with a replayed real exclusion and the share assigned either a real exclusion or unresolved status. For the five added counts this upper edge is descriptive: it does not bound production or real incompatibility, because witnesses and exclusions there answer different questions. Counts 5, 10, 20 and 40 are the main-study cells, which the audit covers. The nine predeclared same-parity comparisons (5 versus 7, 5 versus 15 and 6 versus 40 in each regime) all had adjusted bootstrap envelopes, and descriptive ranges formed from real exclusion radii and production scores, that include zero. Some finite-design differences of these shares were positive, for example $[0.016,0.102]$ for 5 minus 15 events and $[0.047,0.078]$ for 6 minus 40 events at the month boundary. A universal low-count penalty is not established. In both 17-minute regimes both acceleration floors bind, so every admissible sequence has $\acc=(n-h)/h$: $3/2$, $4/3$ and $8/7$ at 5, 7 and 15 events and 1 at even counts (Section~\ref{sec:domain}). The production calculator returned exactly this value for every saved short-window target and witness at all nine counts, so the count-specific acceleration targets were already consistent and parity alone does not explain the short-window incompatibilities. At a fixed count in these regimes, remixing acceleration from another same-window donor cannot change its value; the identity matters when an identical acceleration request is compared across counts.

\subsection{Matched additions of a constraint}\label{sec:ordering}

\begin{figure}[!tbp]
\centering
\includegraphics[width=\textwidth]{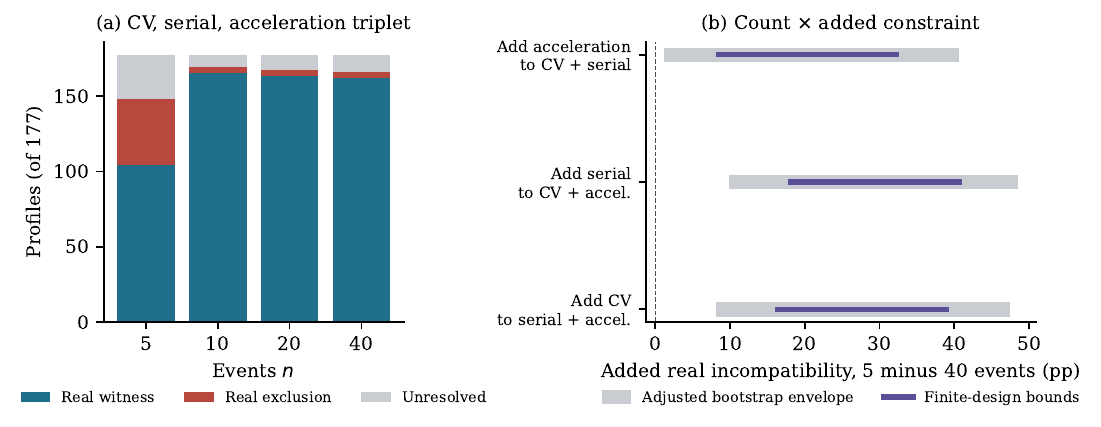}
\caption{Matched constraint additions for CV, serial correlation and acceleration. (a) Real feasibility at radius one of the 177 centre-screened profiles when all three are imposed: real witness, real exclusion, unresolved. (b) Added real incompatibility from adding the third statistic, five minus forty events, in percentage points: finite-design bounds and adjusted block-bootstrap envelopes.}\label{fig:ordering}
\end{figure}

Remixing donors changes the requested values but not the number of constraints, so it does not test what happens when a constraint is \emph{added}. A separate ordering study froze 192 profiles in 96 donor blocks (one coherent and one mixed profile per block; source counts 5, 10, 20 and 40 and Dirichlet concentrations 0.3, 1 and 5) and imposed identical CV, serial and acceleration values at four counts, for each of the three pairs and the triplet (3,072 conditions: 2,886 witnessed, 123 with a replayed real exclusion at radius one, 63 unknown). To put both outcomes on one criterion, real feasibility at radius one, we enclosed the exact panel error of every saved witness with exact rational arithmetic and outward-rounded interval arithmetic: all 2,886 have real error at most $0.99907$, so every witness is also a real witness, and every certificate excludes the guarded closed real ball of radius one (\texttt{verification/ordering\_real\_criterion.py}). The classification below is therefore a classification of real feasibility at radius one. Every condition used the 60-day window from 15 January 2012 at 12:00 to 15 March 2012 at 12:00, over which the five-event acceleration attains its whole clipped range $[0.1,10]$. A profile passes the prespecified \emph{five-event centre screen} if each requested centre lies inside the exact five-event range of its statistic: CV in $[0,\sqrt3]$, serial correlation strictly inside $(-\cos(\pi/5),\cos(2\pi/5))$ with a $10^{-5}$ margin (Proposition~\ref{prop:serial} and \citealp{Kan2010}), and acceleration in $[0.1,10]$. This screen was fixed in the protocol before any search, so no excluded profile rests on a failed search. It tests centres, not tolerance bands: a serial-correlation target of 0.32 fails it, although the five-event maximum $\cos(2\pi/5)\approx0.309$ lies within the tolerance of 0.05. The screen therefore defines a clean comparison subset; it does not show that the 15 excluded profiles are infeasible at five events. The 177 retained profiles come from 91 of the 96 blocks (86 contribute two profiles and 5 contribute one). For a starting pair, the effect of adding the third statistic is the incompatible share of the triplet minus that of the pair; the paired contrast is this effect at five events minus the effect at forty. Because a triplet is incompatible whenever its pair is, the bounds use this nesting when an outcome is unknown. Approximate bootstrap envelopes resample the 96 donor blocks within source-count and concentration strata, pool the retained profiles of the drawn blocks (so a block is weighted by its number of retained profiles) and adjust the six tails of the three contrasts. Among the 177 profiles passing the centre screen, the added real incompatibility at radius one was larger at five events than at forty for every choice of added statistic, with finite-design bounds and adjusted bootstrap envelopes excluding zero (Table~\ref{tab:ordering} and Figure~\ref{fig:ordering}). Recomputing the bounds and the bootstrap on the real criterion reproduces the original values exactly, because no witness changed status.

\begin{table}[!tbp]
\caption{Matched constraint additions, 177 centre-screened profiles, classified by real feasibility at radius one (every saved witness is a real witness; every exclusion is a replayed real exclusion): finite-design bounds on the added real incompatibility from imposing the third statistic, five minus forty events. Envelopes are block-bootstrap envelopes adjusted over the three contrasts.}\label{tab:ordering}
\footnotesize
\begin{tabular*}{\textwidth}{@{\extracolsep\fill}lll}
\toprule
Starting pair (added statistic) & Finite-design bounds & Adjusted bootstrap envelope \\
\midrule
CV, serial (acceleration) & [0.085, 0.322] & [0.011, 0.406] \\
CV, acceleration (serial) & [0.181, 0.407] & [0.099, 0.486] \\
Serial, acceleration (CV) & [0.164, 0.390] & [0.082, 0.475] \\
\botrule
\end{tabular*}
\end{table} This is a count-by-added-constraint interaction in real feasibility at radius one, for one triplet under one construction; an earlier CV/Gini/maximum-gap panel showed mixed directions, including larger effects at higher counts.

\section{Attribution and repair}\label{sec:repair}

\subsection{Single-metric deletions}

A frozen pilot of 1,152 full-vector targets (12 source blocks, each with three windows, crossed with counts 5, 10, 20 and 40, remix levels 0, 2, 4 and 6 and two independent target draws: $12\times3\times4\times4\times2$) was revisited as methods improved; its final classification is 804 feasible, 217 incompatible and 131 unknown, where ``incompatible'' counts replayed real exclusions under the historical guarded radius-one rule (Section~\ref{sec:domain}). For each target we evaluated the full vector and all 23 single non-anchor deletions, giving 27,648 conditions. The audit recalculated 39,144 distinct saved witnesses, checked every variant, replayed 6,938 error-ball certificates and replayed 220 inherited proofs covering the 217 full incompatibilities.

\begin{figure}[!tbp]
\centering
\includegraphics[width=\textwidth]{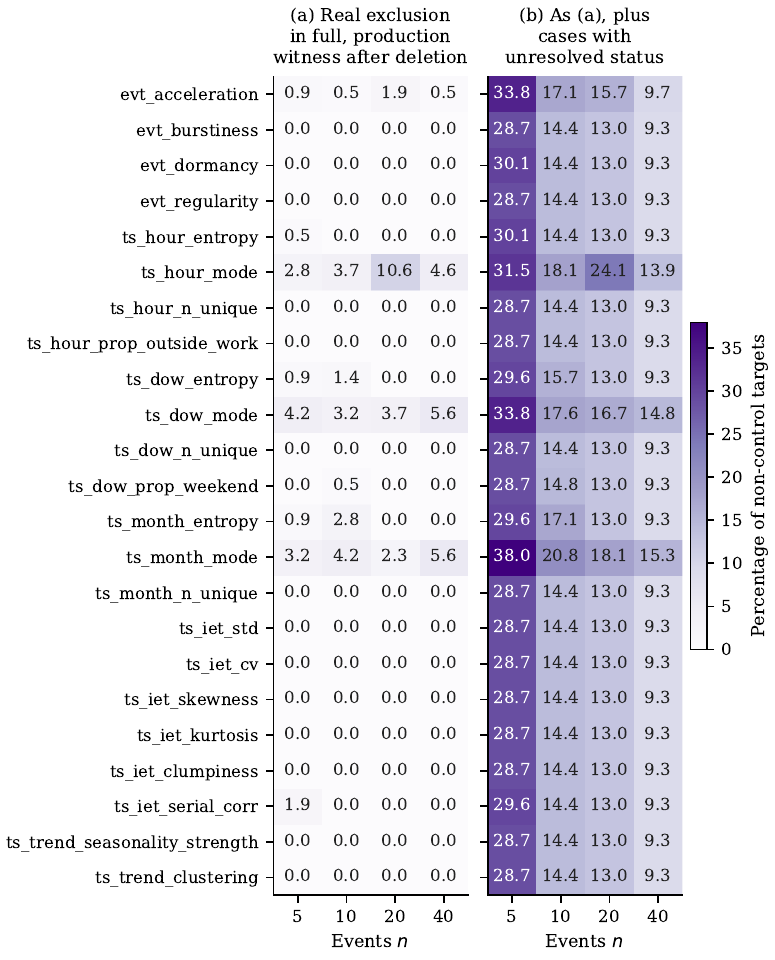}
\caption{Single-feature deletions on the pilot. Each cell is a percentage of all 216 non-control targets at that count (72 per regime): (a) targets with a replayed real exclusion in full that have a production witness after the deletion; (b) the same plus every target whose full or deleted status is unresolved and that has no witness in full. Outcomes follow the historical rule; they are not guarantees of restoration under one feasibility definition. Target 66, whose restoration is established for production scores by its own enumeration (Section~\ref{sec:repair}), is an exception.}\label{fig:restore}
\end{figure}

The 217 incompatible targets fall into three mutually exclusive groups: 140 have at least one deletion with a verified witness; 46 retain a real exclusion after every single deletion; and for the remaining 31 no deletion has a witness and at least one deletion is unresolved. For each of the 46, every single deletion still left a real exclusion at radius one, so no single deletion restores real feasibility at that radius; identifying disjoint minimal conflict sets would require further analysis. Aliased features complicate attribution: deleting CV alone leaves the same variance requirement in standard deviation and clustering, so a small deletion effect does not imply that a feature is unconstrained. Figure~\ref{fig:restore} shows, by deleted feature and count, how often a real exclusion of the full request was followed by a passing production witness after the deletion (panel a), and how often this or an unresolved status occurred (panel b). A deletion is counted in panel a only when the full request has a replayed real exclusion and the deleted request has a witness. A witnessed deletion of a full request of unknown status does not by itself show that the deletion was needed, so it is counted only in panel b of Figure~\ref{fig:restore}.

\subsection{Coherent construction and bounded repair}

Computing a whole feature vector from an admissible sequence guarantees its coherence under the same domain and calculator. Repairing an arbitrary request is harder: it requires searching the admissible domain and reporting the achieved replacement with its error bounds. The repair procedure selects an admissible sequence, recomputes all 28 features and returns that vector as the replacement, measuring its error against the original request with \eqref{eq:error}. Across 1,152 retained replacements, search improved on the best of 32 original donors in 670 cases, and the median achieved repair error fell from 2.003 to 0.905. These figures include the 288 coherent controls, whose source donor is among the 32 and whose error is therefore zero. Among the 864 remixed requests, all 670 improvements occurred and the median fell from 2.832 to 0.999. Among the 348 remixed pilot requests for which no witness was found, 217 had a real exclusion and 131 were unresolved; in none did the production score $U$ equal the real exclusion radius $r$ (median descriptive difference $U-r$ of 0.957), so no repair of these 348 is shown to be optimal. The 288 coherent controls have known optimal error zero, and the 348 unknowns of the main study are a different group. These are descriptive comparisons of achieved errors; a nearest attainable vector would require an optimality argument.

\begin{table}[!tbp]
\caption{Worked repair cases from the pilot. $r$ is the largest nominal ladder radius whose closed real error ball was excluded by a replayed certificate (the radius passed to the verifier equalled the nominal one), so $r\le E^*_{\mathbb R}$; $U$ is the best production score, so $U\ge E^*_{\rm prod}$. The two bound different quantities and form no interval for either optimum. Statuses follow the historical rule: ``incompatible'' is a replayed real exclusion.}\label{tab:repairs}
\begin{tabular*}{\textwidth}{@{\extracolsep\fill}rlll}
\toprule
Target & Purpose & Full-vector status & $r$; $U$ \\
\midrule
202 & Aliased CV, std and clustering & Feasible & 0; 0.912 \\
66 & A restoring single deletion & Incompatible & 1; 1.104 \\
29 & Overlapping conflicts & Incompatible after every deletion & 2; 3.358 \\
90 & Categorical cost at radius two & Incompatible & 1.999999; 2 \\
9 & Genuinely unresolved & Unknown & 0; 1.898 \\
\botrule
\end{tabular*}
\end{table}

Table~\ref{tab:repairs} gives five cases. For target 66, deleting either weekend proportion or month entropy restores feasibility. The 17-minute month-boundary window contains only two joint hour--weekday--month label cells; if $k$ events precede midnight, the weekend proportion requires $k=5$ while the month-entropy interval permits $k\in\{3,4,6,7\}$, an empty intersection. The displayed $r=1$ is the nominal radius at which the ladder stopped; enumerating $k$ directly gives a larger effective radius, because $k=5$ leaves a month-entropy residual of $1.10376\ldots$, $k=4$ misses the requested weekday mode (cost two) and $k=6$ leaves a weekend residual of two, so $E^*_{\mathbb R}\ge1.1037>\theta$ against the rounded candidate score $U=1.104$. The same enumeration settles the production question, since the labels are exact integers and the production shares and entropy differ from their real values by less than $10^{-12}$ tolerance units (\texttt{verification/target66\_effective\_radius.py}). For target 29, every single deletion leaves a replayed real exclusion, which shows overlapping restrictions without making every field necessary. For target 90 the real certificate reaches radius $1.999999$, below two, where categorical labels are still enforced, and a production candidate with one categorical mismatch scores 2. The two numbers bound different quantities, the real and the production optimum, and do not bracket a single optimum; their closeness reflects the fixed categorical cost, not a geometric distance. For target 9, removing acceleration admits a witness and the best full-vector candidate misses only acceleration, with error 1.898, but no exclusion of the original problem is known; the target remains unknown, and the deletion alone does not establish a minimal conflict.

\section{Discussion}\label{sec:discussion}

\paragraph{Implications for target construction.} The most reliable way to build a coherent target is to compute it from an admissible sequence with the same calculator and domain. When targets must be specified by hand or mixed from several sources, they should be checked before generation, and rounded values should be supplied with interval semantics. Requests for aliased features should be checked for a common implied interval. Replacing them by one representative preserves an existing request only if the representative's acceptance set equals the intersection of all the original inverse tolerance bands; for example, the log-regularity and burstiness bands can tighten a raw CV band, so the consolidated requirement should be stated as that intersection.

\paragraph{Implications for benchmarks.} A generator benchmark on statistic targets should classify every target as feasible, certified incompatible or unknown, and report generator performance on the feasible set separately. Achieved error should not be read as minimum achievable error: in our study the achieved-error penalty at low counts was clearer than the corresponding bounds on minimum achievable error. Overlapping studies of the same targets should not be pooled into a larger sample.

\paragraph{Scope.} This paper characterises and certifies joint feasibility and evaluates a checker; how feasibility information should be built into conditional generators, their sampling and their losses, and into applied pipelines, is deferred to future work.

\paragraph{Transfer.} The features studied here are standard (burstiness, clumpiness, calendar entropies and inter-event moments), but the specification is a particular production implementation, and branches such as the acceleration floor or the chronological tie rule affect feasibility. The methodology transfers to any branch-defined statistic map, but each new map needs its own sound exclusion rules: specify the map exactly, classify with production-verified witnesses and replayable certificates, and keep unknowns visible.

\paragraph{Limitations.} The exact results cover selected panels, and the implemented sorted-simplex solver handles three to five events only. The full 28-dimensional problem is not solved: 348 of 2,304 requests in the main study and 131 of 1,152 pilot targets remain unknown. The targets are donor-mixed synthetic requests, so we do not estimate the prevalence of impossible requests in real applications. The calendar checker supports naive timestamps and UTC only, not arbitrary daylight-saving calendars. The certificates are exact relative to the implemented definitions, guards and replay code; extensive known-feasible controls and tampering tests support but do not replace an independent proof review. Realism, downstream utility and privacy are separate questions not addressed here.

\section{Conclusion}\label{sec:conclusion}

When the largest gap occupies half the span, a gap Gini of 0.30 is attainable with five events and impossible with eight. At 0.60 the result reverses. Even when the count and span are fixed, the clock time can decide the outcome. In the five-event calendar example, the requested clumpiness, acceleration and weekday entropy are incompatible when both endpoints fall at noon. Moving both endpoints to 22:00 on the same dates gives a sequence that meets all three. Rounding can change the verdict too. At a fixed count and span, rounding the gap standard deviation and coefficient of variation separately can make their tolerance bands incompatible, even when both values came from the same history.

All 768 controls had a verified match, as expected with the source histories among the candidates. Of the 1,536 mixed requests, the checker found matches for 838, ruled out 350 and left 348 unresolved. At the study cutoff, between 22.8\% and 45.4\% of these mixed requests had no solution even with real-valued timestamps. With the same search budget, mean error was lower at forty events than at five in the 17-minute windows crossing a month boundary and in the 60-day windows. We could not establish whether the best possible mean error was lower at forty events in either setting.

For a generator benchmark, we would report the hit rate on requests with a verified witness and give the numbers of exclusions and unresolved requests alongside it. If a generator misses one of the witnessed targets, a reader can inspect a set of timestamps that meets the specification.

\backmatter

\bmhead{Supplementary information} The supplementary material contains the frozen calculator, the exact-panel solvers, the certificate replayer, selected witnesses and certificates (including targets 1113 and 923 and the calendar triplet), and the scripts that build the tables in Sections~\ref{sec:empirical} and~\ref{sec:repair}.

\section*{Statements and Declarations}\label{sec:decl}

\begin{itemize}
\item \textbf{Funding:} The author received no specific funding for this work.
\item \textbf{Competing interests:} The author declares no competing interests.
\item \textbf{Ethics approval and consent to participate:} Not applicable.
\item \textbf{Consent for publication:} Not applicable.
\item \textbf{Data availability:} The donor sequences for the controlled full-vector study were generated from the Dirichlet model of Section~\ref{sec:empirical}, the nine-count extension reuses that paired construction, and the pilot used synthetic donors of the same kind; no public data enter these studies. Two public event logs supply the generator benchmark of Section~\ref{sec:hard}: Online Retail II \citep{Chen2012OnlineRetailII}, distributed by the UCI Machine Learning Repository under a Creative Commons Attribution 4.0 International licence, and BPI Challenge 2017 \citep{vanDongen2017BPI}, distributed by 4TU.ResearchData under the 4TU General Terms of Use. Online Retail II also supplies the 389 sequences of the five-event reconstruction in Section~\ref{sec:exact} and the count, start, span and calculator origin of the five observed contexts in Appendix~\ref{app:supp}. The author holds no rights in either dataset, and neither is redistributed here; both are available from the original sources. A frozen reviewer archive accompanies the submission. It contains the calculator versions used for each study, the target-generation specification and seeds, full-precision inputs for every request, witness timestamps, certificates with a replayer, a manifest mapping each of the 350 final exclusions of the main study to its certificate identifier, block-level outputs, the environment specification, and the commands that replay every certificate, with SHA-256 hashes of the frozen code snapshot each study ran (the checker code was not under version control, so these hashes identify it). Public release follows on acceptance. The copies used were verified against the publishers' files (Online Retail II workbook SHA256 \texttt{bcbe73b3\ldots}; BPI Challenge 2017 log MD5 \texttt{10b37a2f\ldots}, matching the publisher). The historical BPI loader assigned each trace's events to the preceding trace identifier and dropped the first trace (31,508 entities rather than 31,509). All 31,508 retained sequences survive the defect unchanged. Only the identifiers, the first trace and the global origin (moved 24 min 56 s earlier) differ. This affects only the generator benchmark in Section~\ref{sec:hard}. Its BPI column in Table~\ref{tab:benchmark} reports five-seed retraining on the corrected extraction; retraining with five seeds on the historical cache as a control gave arm differences whose 95\% Welch intervals all contained zero ($|\Delta| \le 0.028$ AUC, against between-seed standard deviations of 0.002--0.029; exact permutation tests over all 252 allocations of the ten runs, $p \ge 0.12$). The two arms used the same five training-seed labels but different corpora, corpus order and normalisation, so the prespecified analysis treated the fits as independent; pairing runs by seed label gives the same conclusion (all seven paired 95\% intervals contain zero; exact sign-flip tests over the 32 within-pair assignments, $p\ge0.18$). The Online Retail II column reports a five-seed retraining on the original processed cache. For both datasets, per-seed AUCs with bootstrap intervals, the original single runs, generated samples, the saved classifier feature matrices, the frozen protocols, training logs and checkpoint hashes are in the replication package; the feasibility theory, the Online Retail II reconstruction and the controlled synthetic-target studies do not depend on BPI trace attribution.
\item \textbf{Code availability:} The feature calculator (both the frozen version, SHA-256 \texttt{6ca84aa3\ldots}, that generated the targets, scored the saved candidates and produced every verdict in the controlled studies and the threshold audit, and the current version with the serial-correlation centring correction), checker, certificate replayer and analysis scripts will be released at \url{https://github.com/colinpriest/event-stat-feasibility-checker} on acceptance. As a validation exercise, the current code passes its full test suite (1,121 tests); the saved-sample benchmark AUCs replay exactly from the supplied timestamps with the historical calculator, which predates the serial-correlation centring correction.
\item \textbf{Author contribution:} C.P.\ conceived the study, developed the methods, ran the experiments and wrote the manuscript.
\end{itemize}

\edef\mainfigcount{\arabic{figure}}\edef\maintabcount{\arabic{table}}
\begin{appendices}
\setcounter{figure}{\mainfigcount}\setcounter{table}{\maintabcount}
\gdef\thefigure{\arabic{figure}}\gdef\thetable{\arabic{table}}

\section{Full feature specification}\label{app:spec}

All times are in days. Timestamps are sorted before computation; any non-finite output is replaced by zero. Gaps are $d_i=t_{i+1}-t_i$, $\mu=\bar d$, $\sigma$ the population standard deviation.

\paragraph{Event features.} Rate is $n/T$ if $T>0$ and $n$ otherwise. Time to first event is $\max(0,t_1-o)$ for the calculator origin $o$. Acceleration is \eqref{eq:acc} for $n\ge4$ and 1 otherwise. Burstiness is $(\sigma-\mu)/(\sigma+\mu)$ when $\sigma+\mu>0$ and zero otherwise. Dormancy is $\max_id_i/T$ when $T>0$ and zero otherwise. Regularity is $1/(\sigma/\max(\mu,10^{-12})+10^{-6})$ when $\sigma>0$, $10^6$ when $\sigma=0<\mu$, and zero when $\mu=0$.

\paragraph{Calendar features.} For labels in $B$ bins ($B=24$ hours, 7 weekdays, 12 months) with counts $c_j$, entropy is $-\sum_{c_j>0}(c_j/n)\log(c_j/n)/\log B$, and zero when only one label is occupied. The mode is the most frequent label, with ties resolved in favour of the label whose first occurrence is earliest in chronological order (not the smallest numeric code). Month labels repeat across years, so the month occupancy counts labels, not year--month pairs. Outside-work share counts hours $<9$ or $\ge17$; weekend share counts Saturday and Sunday. The calendar checker supports naive timestamps and UTC.

\paragraph{Inter-event moments.} Skewness is the biased standardised third moment when $m\ge3$ and $\sigma>10^{-10}$, otherwise zero; excess kurtosis is the biased standardised fourth moment minus 3 when $m\ge4$ and $\sigma>10^{-10}$, otherwise zero. Both are clipped to $[-100,100]$. Clumpiness is \eqref{eq:gini}, computed as $(m+1-2\sum_iP_{(i)})/m$ from the cumulative sums $P_{(i)}$ of the sorted normalised gaps and clipped to $[0,1]$; it is zero when all gaps are zero.

\paragraph{Serial correlation.} For $m\ge3$, \eqref{eq:serial} is computed on the differences $d_i-d_1$, centred by their mean; it is zero when the centred norm is zero and is clipped to $[-1,1]$.

\paragraph{Seasonality.} Weekly bins are $\lfloor(t_i-t_1)/7\rfloor$, including intervening empty weeks, giving $L$ bins. If $n<3$, fewer than two bins are occupied or $L<4$, the score is zero. Otherwise, with $w$ the centred bin counts and $X=\mathrm{DFT}(w)$, the score is $\max_{1\le j\le\lfloor L/2\rfloor-1}|X_j|/\sum_{j=0}^{L-1}|X_j|$, and zero if the denominator vanishes. The Nyquist index is excluded at even $L$, and at odd $L$ the highest positive-frequency pair is also excluded. A zero score can therefore describe an alternating pattern whose energy sits in the excluded component.

\paragraph{Clustering.} For $n\ge5$ and $T>0$, clustering is $\min(\sigma/(T/m),10)=\min(\cv,10)$; otherwise zero. Although the implementation comment describes a Hopkins-type statistic, the computed quantity is CV-derived.

\section{Supplementary derivations}\label{app:derivations}

\begin{figure}[h]
\centering
\includegraphics[width=0.55\textwidth]{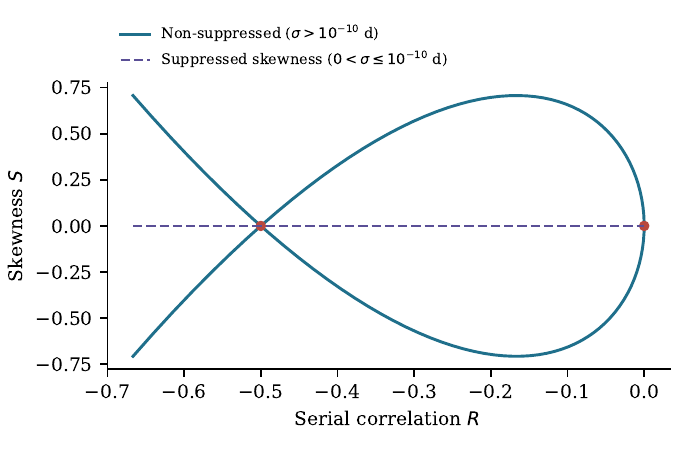}
\caption{Exact skewness--serial range at four events. Solid: the non-suppressed branch ($\sigma>10^{-10}$ days), on which zero skewness permits only $R=0$ or $R=-1/2$ (points). Dashed: the suppressed branch ($0<\sigma\le10^{-10}$ days), on which skewness is reported as zero for every $R\in[-2/3,0]$. Both curves describe the continuous (real-timestamp) domain; on a fixed nanosecond grid only finitely many points are attainable, and gap non-negativity removes parts of the curve at large CV.}\label{fig:four}
\end{figure}

\paragraph{Four-event moment and order curve.} With three gaps standardised as $(z_1,z,z_3)$, $\sum z_i=0$ and $\sum z_i^2=3$ give $z_1+z_3=-z$ and $z_1^2+z_3^2=3-z^2$. Then $R=(z_1z+zz_3)/3=-z^2/3$ and, using $z_1z_3=\{(z_1+z_3)^2-(z_1^2+z_3^2)\}/2=z^2-3/2$, $S=(z_1^3+z^3+z_3^3)/3=z^3-3z/2$. Real $z_1,z_3$ require $z^2\le2$. Figure~\ref{fig:four} plots the curve.

\paragraph{Acceleration half-span caps.} Let $A$ and $B$ be the first- and second-half internal gap sums, $R_h=(n-h)/h$, $q=0.1/T$ and $[a_\ell,a_h]$ the acceleration tolerance interval. If $a_h<10$, put $u=a_h/R_h$; the production inequality $\max(A,q)\le u\max(B,q)$ with $A+B\le1$ implies $A\le\max\{u/(1+u),uq\}$. If $a_\ell>0.1$, put $l=a_\ell/R_h$; then $B\le\max\{1/(1+l),q/l\}$. When a clipping boundary is inside the interval the corresponding cap is relaxed to one. A two-microsecond timestamp guard is propagated through both inequalities in rational arithmetic. Intersecting these caps with per-gap bounds from each ordered month allocation gives the target-682 exclusion.

\paragraph{Month mode and variance.} For a fixed ordered month allocation, every interior event position $p_i$ has a rational interval $[L_i,U_i]$. The squared-gap sum is $Q=p^\top Hp-2b^\top p+1$ with $H$ tridiagonal (2 on the diagonal, $-1$ off it) and $b$ the last coordinate vector. The maximum of convex $Q$ over the ordered box polytope is attained at a vertex and is computed exactly by dynamic programming over the boundary grid. For a lower bound, any non-negative multipliers $\alpha,\beta$ give $Q\ge1+\alpha^\top L-\beta^\top U-c^\top H^{-1}c$ with $c=b+(\alpha-\beta)/2$ and $(H^{-1})_{ij}=\min(i,j)(m-\max(i,j))/m$. Excluding the CV interval for every allocation certifies incompatibility using month mode and CV alone.

\paragraph{Seasonality catalogues.} For four weekly bins and odd $n\ge3$ the minimum seasonality is $1/n$; even counts $n\ge4$ can attain zero and one half, while at $n=2$ the score is zero by the small-count branch. The endpoints do not imply that intermediate values are attainable. The final catalogues are capped at 600,000 histograms, 16 bins and 40 events; beyond these limits the rule abstains, and the target stays unknown unless another rule settles it. The catalogue rules never evaluate a floating-point transform. Each cosine $\cos(2\pi k/L)$ is enclosed using a Machin-formula enclosure of $\pi$ and a Taylor series with remainder, rounded outward to integers at scale $10^{24}$; the squared magnitudes are then integer-bounded quadratic forms in the bin counts, magnitudes are bounded by integer square roots, and the score is enclosed by a rational interval. A histogram is excluded only if its whole enclosure lies outside the target band widened by the guard. The 365-day example of Section~\ref{sec:exact} used a sparse-histogram rule with the same arithmetic and separate limits (at most eight events, 128 bins and 200,000 histograms); its exact upper bound is $273889334455/4561486918833$, which is $0.0600438715114$ rounded up.

\section{Supplementary studies and reproducibility}\label{app:supp}

\paragraph{Focused panel screens.} Table~\ref{tab:screens} summarises focused screens that probe mechanisms across many overlapping panels. Their totals are coverage counts over dependent conditions, not independent replicates, and must not be added across rows.

\begin{table}[h]
\caption{Focused screens (coverage counts; overlapping conditions). ``Feasible'' counts production witnesses at $\theta$; ``Incompatible'' counts replayed real exclusions under the historical guarded radius-one rule (Section~\ref{sec:domain}); production incompatibility is not claimed for these screens.}\label{tab:screens}
\footnotesize
\begin{tabular*}{\textwidth}{@{\extracolsep\fill}lrrrr}
\toprule
Investigation & Conditions & Feasible & Incompatible & Unknown\\
\midrule
Clumpiness and acceleration (final continuation) & 92,928 & 76,359 & 9,229 & 7,340\\
Seasonality & 60,960 & 52,787 & 1,107 & 7,066\\
Skewness and kurtosis & 124,416 & 104,318 & 9,122 & 10,976\\
Serial and calendar (unique conditions) & 310,784 & 270,084 & 10,989 & 29,711\\
Twelve remaining features & 697,344 & 584,142 & 74,896 & 38,306\\
\botrule
\end{tabular*}
\end{table}

\paragraph{Context maps.} Thirty contexts (five observed examples, whose count, start, span and origin come from Online Retail II customer sequences, six count-only, seven duration-only and eleven start-shift alternatives, and a reference) each received the same 223 non-anchor target regions ($30\times223=6{,}690$ evaluations) plus regions specific to that context (3,334 in total, most of them in the expanded maps of the five observed examples), giving 10,024 selected regions: 4,332 feasible, 5,667 incompatible and 25 unknown. Per-context totals range from 233 to 674. A frontier follow-up resolved the 25 as 13 feasible and 12 incompatible. Start shifts produced no confirmed change for pure gap or relative-week targets, as translation invariance requires. These are selected tolerance-region maps, not a partition of the 28-dimensional image.

\paragraph{Fixed-window range atlas.} The atlas contains 648 selected regions across eight counts and three shape and order panels, plus a 147-region four-event curve map. Every region in both maps has a CV target of at least $0.15$ with tolerance $0.05$, so $\sigma\ge0.077$ days throughout and the suppressed skewness branch cannot be reached; treating that branch separately changes no verdict (\texttt{verification/four\_event\_map\_suppressed\_branch.py}). The combined final status is 271 feasible, 521 incompatible and 3 unknown over 795 entries.

\paragraph{Reproducibility.} Each historical result is bound to a frozen source snapshot with SHA256 hashes. Witnesses store timestamps, the achieved vector, active keys, target, context and maximum residual. Certificates store rational data sufficient for independent replay. Wall-clock search budgets can change which unknowns receive witnesses on another machine; this does not affect saved witnesses or certificates. In the observed-context study of this appendix, recomputing the 12,460 pool values with the serial-correlation centring correction changed ten of them by more than $10^{-10}$ (at most $0.0006$, below the 0.05 tolerance) and changed no status in that study; the check does not cover the controlled studies, whose verdicts are tied to the frozen calculator as described in Section~\ref{sec:domain}.

\end{appendices}

\bibliography{references}

\end{document}